\pdfoutput=1
\PassOptionsToPackage{hyphens}{url}
\PassOptionsToPackage{dvipsnames,svgnames,x11names}{xcolor}
\documentclass[12pt]{article}

\usepackage{amsmath,amssymb}
\usepackage{bm}
\usepackage[T1]{fontenc}
\usepackage[utf8]{inputenc}
\usepackage{textcomp}
\usepackage{lmodern}

\makeatletter
\@ifundefined{KOMAClassName}{
  \IfFileExists{parskip.sty}{%
    \usepackage{parskip}
  }{
    \setlength{\parindent}{0pt}
    \setlength{\parskip}{6pt plus 2pt minus 1pt}}
}{
  \KOMAoptions{parskip=half}}
\makeatother
\usepackage{xcolor}
\makeatletter
\ifx\paragraph\undefined\else
  \let\oldparagraph\paragraph
  \renewcommand{\paragraph}{
    \@ifstar
      \xxxParagraphStar
      \xxxParagraphNoStar
  }
  \newcommand{\xxxParagraphStar}[1]{\oldparagraph*{#1}\mbox{}}
  \newcommand{\xxxParagraphNoStar}[1]{\oldparagraph{#1}\mbox{}}
\fi
\ifx\subparagraph\undefined\else
  \let\oldsubparagraph\subparagraph
  \renewcommand{\subparagraph}{
    \@ifstar
      \xxxSubParagraphStar
      \xxxSubParagraphNoStar
  }
  \newcommand{\xxxSubParagraphStar}[1]{\oldsubparagraph*{#1}\mbox{}}
  \newcommand{\xxxSubParagraphNoStar}[1]{\oldsubparagraph{#1}\mbox{}}
\fi
\makeatother

\usepackage{longtable,booktabs,array}
\usepackage{calc} 
\usepackage{etoolbox}
\makeatletter
\patchcmd\longtable{\par}{\if@noskipsec\mbox{}\fi\par}{}{}
\makeatother
\IfFileExists{footnotehyper.sty}{\usepackage{footnotehyper}}{\usepackage{footnote}}
\makesavenoteenv{longtable}
\usepackage{graphicx}
\makeatletter
\def\maxwidth{\ifdim\Gin@nat@width>\linewidth\linewidth\else\Gin@nat@width\fi}
\def\maxheight{\ifdim\Gin@nat@height>\textheight\textheight\else\Gin@nat@height\fi}
\makeatother
\setkeys{Gin}{width=\maxwidth,height=\maxheight,keepaspectratio}
\makeatletter
\def\fps@figure{htbp}
\makeatother

\makeatletter
\@ifpackageloaded{caption}{}{\usepackage{caption}}
\AtBeginDocument{%
\ifdefined\contentsname
  \renewcommand*\contentsname{Table of contents}
\else
  \newcommand\contentsname{Table of contents}
\fi
\ifdefined\listfigurename
  \renewcommand*\listfigurename{List of Figures}
\else
  \newcommand\listfigurename{List of Figures}
\fi
\ifdefined\listtablename
  \renewcommand*\listtablename{List of Tables}
\else
  \newcommand\listtablename{List of Tables}
\fi
\ifdefined\figurename
  \renewcommand*\figurename{Figure}
\else
  \newcommand\figurename{Figure}
\fi
\ifdefined\tablename
  \renewcommand*\tablename{Table}
\else
  \newcommand\tablename{Table}
\fi
}
\@ifpackageloaded{float}{}{\usepackage{float}}
\floatstyle{ruled}
\@ifundefined{c@chapter}{\newfloat{codelisting}{h}{lop}}{\newfloat{codelisting}{h}{lop}[chapter]}
\floatname{codelisting}{Listing}

\makeatother
\makeatletter
\@ifpackageloaded{caption}{}{\usepackage{caption}}
\@ifpackageloaded{subcaption}{}{\usepackage{subcaption}}
\makeatother

\usepackage[]{natbib}
\usepackage{bookmark}

\IfFileExists{xurl.sty}{\usepackage{xurl}}{} 
\hypersetup{
  pdftitle={Title},
  pdfauthor={Author 1; Author 2},
  pdfkeywords={3 to 6 keywords, that do not appear in the title},
  colorlinks=true,
  linkcolor={blue},
  filecolor={Maroon},
  citecolor={Blue},
  urlcolor={Blue},
  pdfcreator={LaTeX via pandoc}}

\newcommand{\anon}{1}

\begin{document}
\date{}

\def\spacingset#1{\renewcommand{\baselinestretch}%
{#1}\small\normalsize} \spacingset{1}


\if1\anon
{
  \title{\bf Identifying Time Series with Common Transition Probability Matrices and Similar Regime Inferences in Markov-Switching Models}
  \author{Edoardo Otranto\hspace{.2cm}\\
     Department of Social Sciences and Economics, Sapienza University of Rome \\
     edoardo.otranto@uniroma1.it\\
    and \\
     Luca Scaffidi Domianello\\Department of Economics and Business, University of Catania\\
     luca.scaffidi@unict.it}
  \maketitle
} \fi

\if0\anon
{
  \bigskip
  \bigskip
  \bigskip
  \begin{center}
    {\LARGE\bf Title}
\end{center}
  \medskip
} \fi

\bigskip
\begin{abstract}
We propose a frequentist clustering algorithm to identify groups of time series sharing the same transition probability matrix (TPM) in Markov-Switching (MS) models and to assess whether they also exhibit common regime dynamics. The procedure comprises two sequential phases. First, series with similar TPMs are grouped using the Frobenius distance and Wald tests for transition probability equality. Second, within each group, series with similar regime inferences are identified via Hamming distances and likelihood-based comparisons of alternative multivariate MS specifications. This framework enables data-driven selection of parsimonious multivariate models, ranging from independent Markov chains to common and block-specific regime structures, without pre-specifying the number of groups. Monte Carlo experiments show strong performance across different data-generating processes and sample sizes. An empirical application to US stock indices and Treasury bond yields illustrates its ability to detect common transition dynamics while distinguishing groups with different regime inferences.
\end{abstract}

\noindent%
\vfill

\newpage
\spacingset{1.8} 

\section{Introduction}\label{sec:intro}
 The widespread use of Markov-Switching (MS) models, introduced by \cite{Hamilton89} in the econometric literature and subsequently adopted in other fields, such as finance \citep[see, for example,][]{go15} and neuroscience \citep{Degrasetal2022}, stems from their flexibility in capturing and identifying abrupt changes in the dynamics of time series. This is achieved by introducing a Markov chain whose states represent different regimes of the variable under study. For example, in business cycle analysis, a two-state model typically distinguishes between expansion and recession regimes.

The increasing globalization of economic phenomena, the strong relationships between variables and countries (including spillover and contagion effects), and advances in computational tools have all contributed to the growing interest in multivariate models. This development has also influenced the MS framework, leading first to the introduction of general MS-VAR models \citep{Krolzig:1997} and subsequently to specific MS models for spillover effects \citep{GalloOtranto:2008}, volatility \citep{Hamitonsusmel94}, the business cycle \citep{Phillips:1991}, and the relationship between volatility and the business cycle \citep{HamiltonLin:1996}. Although the examples cited above mainly concern bivariate models, advances in computing have recently made extensions to higher-dimensional settings increasingly feasible. However, conventional multivariate MS models impose a common transition probability matrix (TPM), and hence a single latent Markov chain, for all the variables involved. This specification implies that all variables share the same regime transitions, an assumption that may have an interesting interpretation in terms of co-movement but should be empirically assessed. More flexible specifications allow for multiple Markov chains \citep{Otranto2005}, in which the state of one variable can influence the state of another \citep[see also][]{SolaSpagnoloSpagnolo:2002,Owyangetal:2022}, for example, through interactions between their TPMs. Other approaches allow for factors specific to each variable to influence its TPM \citep{Agudzeetal:2022}.

The problem of identifying groups of time series that share the same TPM in MS models was addressed within a Bayesian framework by \citet{FruKau:2008}. Their key idea is that multiple time series may share a finite number of latent regimes. By applying clustering techniques based on MS dynamics, they identify groups of time series governed by the same TPM. In particular, time series belonging to the same cluster share a common TPM, whereas those belonging to different clusters are characterized by different TPMs. The number of clusters can either be fixed a priori or selected by comparing alternative models, for example, through Bayes factors or marginal likelihoods.

The approach of \citet{FruKau:2008} has been employed in several applications involving multivariate MS models, particularly in business cycle analysis. \citet{Kauf:2010} uses this method to identify groups of time series within a dynamic framework that distinguishes between leading and coincident indicators, with the aim of identifying turning points in the business cycle. \citet{HamiltonOwyang2012} investigate regional business cycles in the United States, allowing the data to determine regional clusters based on co-movements in state-level employment growth rates and other observable characteristics. Similarly, \citet{Owyangetal:2022} extend this line of research by introducing a contagion mechanism into the TPM.

A more recent alternative approach, also developed within a Bayesian framework, was proposed by \citet{Agudzeetal:2022}. They introduce a Panel Markov-Switching model with Interacting Chains, in which each time series is governed by its own latent Markov chain. These chains interact through a multilayer network, whose links may be based on geographical, economic, or endogenous relationships, thereby allowing for endogenous synchronization across units.

All the Bayesian approaches mentioned above use Dirichlet priors for the transition probabilities and Gibbs sampling to generate the latent state sequences.

A key reason why this problem has mainly been addressed within a Bayesian framework is the difficulty of conducting standard frequentist tests to compare two alternative models: one in which the series share the same TPM (under the null hypothesis) and another in which they have different TPMs (under the alternative hypothesis). The two specifications imply that some transition probabilities under the alternative hypothesis are not identified under the null hypothesis. Consequently, classical test statistics, such as the likelihood ratio statistic, do not generally have their usual asymptotic distribution. See \citet{Hansen92} for a discussion of this issue in the context of MS models and \citet{OtrantoScaffidi:2025} for a literature review and a proposal based on fuzzy clustering to detect the number of states. Some solutions to related problems, although not specifically developed for MS models, have been proposed in the literature. In particular, \citet{KeltonKelton:1985} and \citet{Adnan2015} consider transition probability estimates obtained from contingency tables; \citet{TattarVaman:2008} and \citet{FriedWolfer2022} test the equality between estimated and theoretical TPMs; and \citet{Bakoyannis:2020} proposes a fully nonparametric approach to test the equality of two nonhomogeneous TPMs.

An important practical consideration is that time series sharing the same TPM do not necessarily exhibit the same regime inference. Regime inference is based on the estimated probability of each state at every time point and depends not only on the TPM but also on the dynamic structure of the model and on the estimates of all its unknown parameters. This distinction has important implications for multivariate model specification. A multivariate MS model with a single latent Markov chain is appropriate when both the TPM and the inferred regime sequence are common across the series. Conversely, when the TPM is the same but the inferred regime sequences differ, a multivariate MS model with homogeneous but independent Markov chains is more appropriate.

We propose an algorithm consisting of two phases: (1) identifying clusters of time series that share the same TPM, following the approach of \citet{FruKau:2008}, but providing a data-driven cluster selection procedure within a frequentist framework; and (2) identifying, among the series sharing the same TPM, those that exhibit either common or different regime inferences. The clustering procedure is model-based\footnote{In this paper, the term model-based clustering is used in a broader sense, following the perspective discussed by \citet{LIAO2005}. Specifically, time series are grouped according to the similarity of the patterns that characterize them, rather than through a finite mixture model in which cluster membership is treated as a latent variable. Nevertheless, within each cluster, a latent variable describes the dynamic of the series.} and relies on several statistical tools. In the first phase, we use the Frobenius distance between TPMs to identify the most similar matrices and the Wald statistic to test for equality between TPMs. In the second phase, we use the Hamming distance to identify groups of series with similar regime inferences and a likelihood-based criterion (e.g., BIC) to compare alternative multivariate MS specifications. Furthermore, the first phase relies on comparisons between univariate models, making the procedure computationally feasible even when a large number of time series is considered.

The models compared at each stage of the algorithm are highly flexible, since all parameters other than those defining the TPMs are allowed to differ across series. In principle, the series may even follow different MS specifications. Thus, the comparisons focus exclusively on the TPMs, rather than requiring the remaining model parameters to be equal.

We evaluate the proposed approach through Monte Carlo simulations and an empirical application to a real dataset. The proposed procedure provides a tool for identifying the most appropriate TPM structure when specifying multivariate MS models.

The remainder of the paper is organized as follows. In Section \ref{sec:ms}, we briefly introduce the general multivariate MS framework, considering three different relationships between time series, which also determine the structure of the TPMs: independent time series (Subsection \ref{sec:ums}), a common TPM (Subsection \ref{sec:mms}), and blocks of time series sharing the same TPM (Subsection \ref{sec:msblock}). Section \ref{sec:algorithm} describes the algorithm for identifying similar TPMs and common regimes, presenting the statistical tools employed (Subsection \ref{sec:tools}) and the steps of the procedure (Subsection \ref{sec:alg}). The Monte Carlo experiments are presented in Section \ref{sec:MC}, while Section \ref{sec:appl} illustrates the proposed approach through an application to a set of US stock indices and Treasury bond yields. Finally, Section \ref{sec:concl} provides some concluding remarks. Details of the estimation procedure are reported in the Appendices.

\section{Markov-Switching Models}\label{sec:ms}
MS regressions were introduced by \citet{Goldfeld_Quandt_1973}, while a comprehensive study of these models was provided by \citet{Lindgren:1978}. Their widespread adoption and further development, particularly in the econometric literature, are largely due to the pioneering work of J.D. Hamilton on autoregressive (AR) models, beginning with \citet{Hamilton89} and \citet{ham90}. In these papers, Hamilton applied MS models to the analysis of the United States Gross Domestic Product, identifying periods of economic expansion and recession as unobservable states.

The basic idea underlying these models is that the dynamics of an observed time series depend on an unobservable state (or regime) that evolves according to a discrete-state Markov chain. MS models were originally developed for univariate time series and subsequently extended to the multivariate framework. In the multivariate setting, an important open issue is whether all variables should share the same latent states (and hence the same Markov chain), leading to a simpler and more parsimonious specification, or whether each variable should be allowed to evolve according to its own state dynamics, at the cost of a substantially larger number of parameters and increased computational complexity. Before presenting our proposal for assessing and reducing the number of distinct Markov chains in multivariate models, we briefly review the main features of univariate MS models and then discuss the multivariate specifications (Subsections \ref{sec:ums}--\ref{sec:msblock}) considered in our approach.

Let us consider $K$ time series, $\left\lbrace y_{kt}: k=1,\dots,K;\; t=1,\dots,T\right\rbrace$. We assume that each series $k$ is generated by an MS-AR model of order $p$ with $J$ states, denoted by MS($J$)-AR($p$):\footnote{Unlike Hidden Markov Models (HMMs), MS models allow the conditional distribution of the observed variable, say $y_{kt}$, to depend not only on the current regime but also on its lagged values, $y_{kt-r}$, and on previous regimes, $s_{kt-r}$, for $r\geq1$.}
\begin{equation} y_{kt}=\mu_{ks_{kt}}+\sum_{r=1}^p \phi^{(k)}_{rs_{kt}} \left(y_{kt-r}-\mu_{ks_{kt-r}}\right)+\sigma^{(k)}_{s_{kt}}\varepsilon_{kt}, \qquad \varepsilon_{kt} \sim N(0,1),  \quad k=1,\dots,K,\label{ms_ar} 
\end{equation} 
where $\varepsilon_{kt}$ are independent and identically distributed (i.i.d.) disturbances with zero mean and unit variance, and are independent of $s_{k\tau}$ for all $t$ and $\tau$. The latent process $s_{kt}$ is a first-order finite-state Markov chain that governs all the regime-dependent parameters in \eqref{ms_ar}. It takes values in $\{1,\dots,J\}$, and its stochastic properties are characterized by the TPM $\bm{\Pi}^{(k)}$.

Assuming time-invariant transition probabilities, the elements of $\bm{\Pi}^{(k)}$ are defined as
\begin{equation*} p_{ij}^{(k)}=\mathrm{Pr}(s_{kt}=j|s_{kt-1}=i), \qquad i,j=1,\dots,J,  \ \text{and} \ k=1,\dots,K,
\end{equation*} 
with $\sum_{j=1}^J p_{ij}^{(k)}=1$ for each $i=1,\dots,J$ and $p_{ij}^{(k)}\geq0$ for all $i,j=1,\dots,J$ and $ k=1,\dots,K$.


The vector of regime-specific parameters is 
\[ \bm{\alpha}^{(k)}_{j}=\left(\mu_{kj},\phi^{(k)}_{1j},\dots,\phi^{(k)}_{pj},\sigma^{2(k)}_{j}\right)^\top, \] 
where $\mu_{kj}$ denotes the mean level of series $k$ in regime $s_{kt}=j$, $\bm{\phi}^{(k)}_{j}=\left(\phi^{(k)}_{1j},\dots,\phi^{(k)}_{pj}\right)^\top$ is the vector of autoregressive coefficients in regime $s_{kt}=j$, and $\sigma^{2(k)}_{j}$ is the regime-dependent variance of the innovations. Within a given regime, the dynamics of the observed series are governed by a conventional dynamic model.
Under the usual covariance-stationarity conditions,\footnote{Throughout the paper, we impose the usual sufficient condition for covariance stationarity, requiring that, for each regime, the roots of the corresponding characteristic polynomial lie outside the unit circle. Although weaker conditions based on the top Lyapunov exponent are available \citep{BougerolPicard:1992}, this assumption is standard in the applied MS literature.} specification \eqref{ms_ar} implies a time-varying unconditional mean, $\mu_{kj}$, determined by the regime prevailing at time $t$. Furthermore, the mean-adjusted parameterization of the MS($J$)-AR($p$) model adopted here implies an immediate shift in the mean level of the series whenever a regime change occurs.\footnote{See \citet{Krolzig:1997} for a discussion of the differences between switching-intercept and switching-mean specifications.}

The TPM $\bm{\Pi}^{(k)}$, the initial state distribution $\bm{\rho}^{(k)}$,\footnote{Treating the initial distribution as an additional parameter, rather than fixing it at the stationary distribution, allows closed-form expressions for the estimates of the TPM elements.} and the remaining parameters describing the regime-dependent conditional distribution are collected in
\[ \bm{\alpha}^{(k)}=\left(\bm{\alpha}_1^{(k)\top},\dots,\bm{\alpha}_J^{(k)\top}\right)^\top, \] 
and
\[ \bm{\theta}^{(k)}=\left(\bm{\rho}^{(k)\top},\mathrm{vec}(\bm{\Pi}^{(k)})^\top,\bm{\alpha}^{(k)\top}\right)^\top. \] Finally, the parameters of the $K$ univariate models are collected in
\[ \bm{\Theta}^{U}=\left(\bm{\theta}^{(1)},\dots,\bm{\theta}^{(K)}\right). \]

\subsection{K independent time series}\label{sec:ums}
The simplest multivariate specification assumes that $\varepsilon_{kt}$ is independent of $\varepsilon_{k'\tau}$ for all $k\neq k'$ and all $t$ and $\tau$. Moreover, the latent processes are mutually independent, that is, $\left\{s_{kt}\right\}_{t=1}^T \perp \left\{s_{k't}\right\}_{t=1}^T$ for all $k\neq k'$. Consequently, the $K$ univariate models can be estimated independently. In particular, the same type of MS autoregressive specification is applied to each series, while all model parameters, including the TPMs, can differ across series.

Within the multivariate framework, one may impose the stronger assumption that all univariate models share the same TPM and the same initial state distribution, namely,
\[
\bm{\Pi}^{(1)}=\cdots=\bm{\Pi}^{(K)}=\bm{\Pi}, \qquad
\bm{\rho}^{(1)}=\cdots=\bm{\rho}^{(K)}=\bm{\rho}.
\]
This specification is referred to as the homogeneous MS($J$)-AR($p$), or HMS($J$)-AR($p$), model.

\subsection{MS-VAR}\label{sec:mms}
The univariate MS models can be extended to a vector process \citep{Krolzig:1997} to investigate whether the variables under consideration share a common latent regime governing changes in the parameters of their data-generating processes (DGPs). This specification introduces a common source of nonlinear dependence across the time series by allowing regime changes to affect their joint distribution.

Let $\bm{y}_{t}=(y_{1t},\dots,y_{Kt})^\top$ denote the $K$-dimensional vector of random variables at time $t$. Its dynamics are described by the following MS diagonal Vector Autoregressive model, hereafter denoted by MS($J$)-DVAR($p$):
\begin{equation}
	\bm{y}_t=\bm{\mu}_{s_t}+\sum_{r=1}^p \bm{\Phi}_{rs_{t}} \left(\bm{y}_{t-r}-\bm{\mu}_{s_{t-r}}\right)+\bm{\Sigma}^{1/2}_{s_t}\bm{\varepsilon}_t, \qquad  \bm{\varepsilon}_t \sim N(\bm{0},\bm{I}_{K}),  \label{eq:ms_ar_mult}
\end{equation}
where $\bm{\varepsilon}_t$ are i.i.d. innovations with zero mean vector and identity covariance matrix $\bm{I}_K$, and are independent of $s_\tau$ for all $t$ and $\tau$. The latent process $\{s_t:t=1,\ldots,T\}$ is a first-order finite-state Markov chain that governs all the regime-dependent parameters in \eqref{eq:ms_ar_mult}. It takes values in $\{1,\ldots,J\}$, and its dynamics are characterized by the TPM $\bm{\Pi}$. Assuming time-homogeneous transition probabilities, its elements are defined as
\begin{equation*}
	p_{ij}=\mathrm{Pr}(s_{t}=j|s_{t-1}=i), \qquad i,j=1,\dots,J,    \label{tranprob_mult}
\end{equation*}
with $\sum_{j=1}^J p_{ij}=1$ for each $i=1,\dots,J$ and $p_{ij}\geq0$ for all $i,j=1,\dots,J$.

The vector $\bm{\mu}_{j}=\left(\mu_{1j},\dots,\mu_{Kj}\right)^\top$ is a $K\times1$ vector whose elements represent the conditional mean levels of the variables in regime $s_t=j$, while $\bm{\Phi}_{rj}$ is a $K\times K$ diagonal matrix:\footnote{Each component of $\bm{y}_t$, conditionally on $s_t$ and $s_{t-1}$, depends only on its own lagged values. Cross-lag effects are excluded because our interest lies in modelling nonlinear regime dynamics rather than lagged interactions among the variables, thereby avoiding an excessive proliferation of parameters.}
\begin{equation*}
	\bm{\Phi}_{rj} =
	\begin{bmatrix}
	\phi_{r1j} &  0 & \cdots & 0 \\
		0 &  \phi_{r2j} & \cdots & 0 \\
		\vdots & \vdots & \cdots & \vdots \\
		0 &  0 & \cdots & \phi_{rKj}
	\end{bmatrix}, \qquad r=1,\dots,p, \qquad j=1,\dots J.
\end{equation*}
Let $\bm{\Sigma}^{1/2}_{j}$ denote a matrix square root of $\bm{\Sigma}_{j}$, such that
\[ \bm{\Sigma}^{1/2}_{j}\bm{\Sigma}^{1/2\top}_{j} = \bm{\Sigma}_{j}, \quad j=1,\dots,J\] 
where $\bm{\Sigma}_{j}$ is the covariance matrix of the conditional distribution of $\bm{y}_t$ given regime $s_t=j$.\footnote{A non-diagonal covariance matrix allows for contemporaneous dependence among the variables that is not explained by the common latent regime.}
Its general form is
\begin{equation*}
	\bm{\Sigma}_{j} =
	\begin{bmatrix}
		\sigma_{11j} &  \sigma_{12j} & \cdots & \sigma_{1Kj} \\
		\sigma_{21j} &  \sigma_{22j} & \cdots & \sigma_{2Kj} \\
		\vdots & \vdots & \cdots & \vdots \\
		\sigma_{K1j} &  \sigma_{K2j} & \cdots & \sigma_{KKj}
	\end{bmatrix}, 
\end{equation*}
which contains $K(K+1)/2$ free parameters. Therefore, a non-diagonal $\bm{\Sigma}_{j}$ captures contemporaneous co-movements among the variables in the dynamic system. 
The regime-specific parameters can be collected, for $j=1,\dots,J$, as follows 
\[ \bm{\alpha}_{j}=\left(\bm{\mu}_{j}^\top,\bm{\phi}_{1j}^\top,\dots,\bm{\phi}_{pj}^\top,\mathrm{vech}\left(\bm{\Sigma}_{j}\right)^\top\right)^\top, \] 
where $\bm{\phi}_{rj}=\left(\phi_{r1j},\dots,\phi_{rKj}\right)^\top$ for $r=1,\dots,p$ and $j=1,\dots,J$.\\
The TPM $\bm{\Pi}$, the initial state distribution $\bm{\rho}$, and the remaining parameters describing the regime-dependent conditional distribution are collected in
\[ \bm{\alpha}=\left(\bm{\alpha}_1^{\top},\dots,\bm{\alpha}_J^{\top}\right)^\top, \] 
and
\[ \bm{\Theta}^{M}=\left(\bm{\rho}^\top,\mathrm{vec}(\bm{\Pi})^\top,\bm{\alpha}^\top\right)^\top. \] 
\subsection{Block MS-VAR}\label{sec:msblock}
The MS($J$)-DVAR($p$) model described above assumes that all variables share a common latent regime. However, this assumption may be overly restrictive. A more flexible specification partitions the vector $\bm{y}_t$ into $G$ subvectors:
\[ \bm{y}_t= \left( \bm{y}_{1t}^\top,\ldots,\bm{y}_{gt}^\top,\ldots,\bm{y}_{Gt}^\top \right)^\top, \] 
where 
\[ \bm{y}_{gt}= \left( y_{g1t},\ldots,y_{gK_gt} \right)^\top, \] $K_g$ denotes the dimension of the $g$th subvector, and \[ K_1+\cdots+K_G=K. \]

Assuming that $\bm{\varepsilon}_{gt}$ is independent of $\bm{\varepsilon}_{g'\tau}$ for all $g\neq g'$ and all $t$ and $\tau$, the vector process is generated by the following Block($G$)-MS($J$)-DVAR($p$) model, hereafter denoted by B($G$)-MS-DVAR($p$):
\begin{equation}
\bm{y}_{gt}=\bm{\mu}^{(g)}_{s_{gt}} + \sum_{r=1}^p \bm{\Phi}^{(g)}_{rs_{gt}} \left( \bm{y}_{gt-r} - \bm{\mu}^{(g)}_{s_{gt-r}} \right) + \bm{\Sigma}^{(g)1/2}_{s_{gt}} \bm{\varepsilon}_{gt}, \quad \bm{\varepsilon}_{gt}\sim N(\bm0,\bm I_{K_g}), \quad g=1,\ldots,G, \label{eq:block-ms_ar_mult} \end{equation}
where $\bm{\varepsilon}_{gt}$ are independent and identically distributed innovations with zero mean vector and identity covariance matrix $\bm{I}_{K_g}$, and are independent of $s_{g\tau}$ for all $t$ and $\tau$. For each block $g$, the latent process $\{s_{gt}:t=1,\ldots,T\}$ is a first-order finite-state Markov chain that governs all the regime-dependent parameters in \eqref{eq:block-ms_ar_mult}. It takes values in $\{1,\ldots,J\}$, where $J$ denotes the number of states associated with the block $g$, and is characterized by the $J \times J$ TPM $\bm{\Pi}^{(g)}$, whose elements, for $g=1,\dots,G$, are defined as
\begin{equation*} p_{ij}^{(g)} = \mathrm{Pr}(s_{gt}=j\mid s_{gt-1}=i), \qquad i,j=1,\ldots,J, 
\end{equation*} 
with $\sum_{j=1}^J p_{ij}^{(g)}=1$ for every $i=1,\ldots,J$, and $p_{ij}^{(g)}\geq0$, for all $i,j=1,\dots,J$ and $g=1,\dots,G$.

All the parameters characterizing the conditional distribution of the subvector $\bm{y}_{gt}$ are governed by the block-specific latent Markov chain $s_{gt}$. Furthermore, we assume that the latent Markov chains are mutually independent across blocks, namely,
\[ \left\{s_{gt}\right\}_{t=1}^T \perp \left\{s_{g't}\right\}_{t=1}^T, \qquad g\neq g'. \] 
Each block follows the same model structure as the MS($J$)-DVAR($p$) specification introduced in \eqref{eq:ms_ar_mult}. Therefore, we refer the reader to the previous subsection for further details on the parameterization.
The regime-specific parameters can be collected as follows 
\[ \bm{\alpha}^{(g)}_j=\left(\bm{\mu}^{(g)\top}_{j},\bm{\phi}^{(g)\top}_{1j},\dots,\bm{\phi}_{pj}^{(g)\top},\mathrm{vech}\left(\bm{\Sigma}_{j}^{(g)}\right)^\top\right)^\top, \] 
where $\bm{\phi}^{(g)}_{rj}=\left(\phi^{(g)}_{r1j},\dots,\phi^{(g)}_{rKj}\right)^\top$ for $r=1,\dots,p$, $j=1,\dots,J$ and $g=1,\dots,G$.\\
The TPM $\bm{\Pi}$, the initial state distribution $\bm{\rho}$, and the remaining parameters describing the regime-dependent conditional distribution are collected in
\[ \bm{\alpha}^{(g)}=\left(\bm{\alpha}_1^{(g)\top},\dots,\bm{\alpha}_J^{(g)\top}\right)^\top, \] 
\[ \bm{\Theta}^{(g)}=\left(\bm{\rho}^{(g)\top},\mathrm{vec}(\bm{\Pi}^{(g)})^\top,\bm{\alpha}^{(g)\top}\right)^\top. \]
Finally, the parameters of the $G$ blocks are collected in
\[ \bm{\Theta}^{B}=\left(\bm{\Theta}^{(1)\top},\dots,\bm{\Theta}^{(G)\top}\right)^\top.\]
When the $G$ blocks share the same TPM and the same initial distribution, i.e.,
\[
\bm{\Pi}^{(1)}=\cdots=\bm{\Pi}^{(G)}=\bm{\Pi}, \qquad
\bm{\rho}^{(1)}=\cdots=\bm{\rho}^{(G)}=\bm{\rho},
\]
this specification is referred to as the homogeneous B($G$)-MS($J$)-DVAR($p$), or HB($G$)-MS($J$)-DVAR($p$), model.
\section{A Clustering Algorithm to Detect Similar TPMs and Common Regimes} \label{sec:algorithm}
Identifying a common TPM across time series subject to MS dynamics is not sufficient to conclude that the series are in the same regime at a given point in time. Even when the TPMs are identical, the inferred regimes may differ across series, since regime inference is based on the smoothed probabilities, which incorporate information from the entire sample. This distinction is particularly relevant when the research objective is to investigate co-movements, common regimes, or, more generally, common features across time series.

For this reason, the proposed algorithm consists of two distinct and sequential phases: (1) identifying time series that share the same TPM; and (2) identifying series with similar regime inferences.

In both phases, we adopt a model-based clustering  approach in which the groups are identified automatically, without requiring the number of groups to be specified in advance. Before describing the steps of the algorithm, we introduce the statistical tools employed in each phase.


\subsection{Statistical tools} \label{sec:tools}
The proposed algorithm combines several statistical tools to identify the relevant MS model structures. It relies on maximum likelihood (ML) estimation of the parameters of both univariate and multivariate MS models. ML estimation can be performed using either an expectation-maximization (EM) algorithm or direct numerical maximization \citep{Hamilton89}. The former is generally preferred because of its robustness and ease of implementation: it reduces estimation to an iterative procedure in which parameter updates often admit simple, and in many cases closed-form, expressions. Here, we employ a variant of the EM algorithm, namely the expectation-conditional maximization (ECM) algorithm \citep[see][]{Meng:1993,Sexton:2000}, which is a subclass of the generalized EM (GEM) algorithm \citep{Dempster77}. In particular, based on the results provided by \cite{Krolzig:1997}, we illustrate closed-form expressions for the conditional maximization (CM) steps, thus avoiding the need for iterative numerical maximization within each M-step. A detailed description of the ECM algorithm is provided in Appendix \ref{est} and the estimation of the MLE covariance matrix in Appendix \ref{covest}. The estimation procedure provides the estimated TPMs used in Phase 1 of the clustering algorithm.

Phase 2 identifies series whose dynamics are governed by the same TPM and whose inferred regimes are similar. In MS models, regime inference is usually based on the smoothed probabilities $\mathrm{Pr}(s_t\mid\mathcal{I}_T)$, where $\mathcal{I}_T$ denotes the information available up to time $T$. These probabilities are computed iteratively using the so-called Kim smoother \citep{Kim1994}, which is applied after running the Hamilton filter \citep{ham90}. The latter provides the filtered probabilities $\mathrm{Pr}(s_t\mid\mathcal{I}_t)$ and the predicted probabilities $\mathrm{Pr}(s_{t+1}\mid\mathcal{I}_t)$. We collect the filtered, predicted, and smoothed probabilities into the $J \times 1$ vectors $\bm{\xi}_{t|t}$, $\bm{\xi}_{t+1|t}$, and $\bm{\xi}_{t|T}$, respectively. In the univariate case, the Hamilton filter computes the first two by iterating:\footnote{Here, for simplicity, we consider the case where the conditional distribution of $\bm{y}_t$ depends only on the current regime (as for the HMM form; see footnote 2). For MS models, the states of the lagged values of $\bm{y}_t$ also influence its distribution; details are provided in Appendix \ref{est}.}

\begin{equation}
\begin{array}{rcl}
\bm{\xi}_{t|t}&=&\frac{\bm{\xi}_{t|t-1} \odot \bm{\eta}_t}{\bm{\eta}_t^\top \bm{\xi}_{t|t-1}},\\
\\
\bm{\xi}_{t+1|t}&=&\bm{\Pi}^{\top}\bm{\xi}_{t|t} \qquad t=1,\dots ,T,
\end{array} \label{eq:hamfil}
\end{equation}
where $\bm{\eta}_t$ is the vector of the $J$ conditional densities evaluated at time $t$, one for each possible state $s_t$.

The Kim smoother computes the vector of smoothed probabilities by iterating:
\begin{equation}
\bm{\xi}_{t|T}=\bm{\xi}_{t|t}\odot \left[\bm{\Pi^{\top}\left(\bm{\xi}_{t+1|T} \oslash \bm{\xi}_{t+1|t}\right)} \right], \label{eq:sp}
\end{equation}
where $\oslash$ denotes element-by-element division. For further details, see \citet[][chap. 22]{Hamilton94}. The inferred state at time $t$ is obtained as the state associated with the largest smoothed probability, that is, the index of the largest element of $\bm{\xi}_{t|T}$. 

The proposed algorithm relies on clustering techniques, which require an appropriate distance measure. In Phase 1, where pairs of TPMs are compared, we use the Frobenius distance between matrices. Let $\bm{P}=\{p_{ij}\}$ and $\bm{Q}=\{q_{ij}\}$ denote two TPMs. Their Frobenius distance is defined as
\begin{equation}
FD=\sqrt{\mathrm{tr}\left[(\bm{P}-\bm{Q})^\top(\bm{P}-\bm{Q})\right]}, \label{eq:fd}
\end{equation}
where $\mathrm{tr}$ denotes the trace operator.
Let $\bm{\xi}_t$ be the $J \times 1$ vector, where 1 corresponds to the state at time $t$, $0$ otherwise; therefore, it can assume $J$ possible distinct values. Following \citet[][chap. 22]{Hamilton94}, the dynamics of $\bm{\xi}_t$ can be expressed by a VAR(1) process: 
\[
\bm{\xi}_t=\bm{\Pi}^\top \bm{\xi}_{t-1}+\bm{v}_t
\]
where $\bm{v}_t=\bm{\xi}_t-\mathrm{E}(\bm{\xi}_t|\bm{\xi}_{t-1}, \bm{\xi}_{t-2},\dots)$ is a sequence of martingale differences. The interpretation of $\bm{\Pi}^\top$ as the matrix of autoregressive coefficients of a VAR process
 provides a motivation for using the Frobenius distance as a measure of dissimilarity between TPMs. In this respect, it is related to the autoregressive (AR) distance proposed by \citet{Piccolo:1990} for univariate autoregressive processes, which is defined as the Euclidean distance between the vectors of AR coefficients of two models.
In the two-state case, the Frobenius distance has the following simplified expression:
\[
\sqrt{2\left[(p_{11}-q_{11})^2+(p_{22}-q_{22})^2\right]}.
\]

In Phase 2, the algorithm compares the inferred state sequences of pairs of time series. We use the Hamming distance, introduced in coding theory by \citet{Hamming:1950} to detect and correct errors in codewords. Given two strings of symbols of equal length, the Hamming distance is defined as the number of positions at which the corresponding symbols differ. In our setting, the symbols are the state labels obtained at each time point through regime inference based on the smoothed probabilities in (\ref{eq:sp}). Thus, the two strings being compared are the inferred state sequences of the two time series.

Finally, to avoid subjective choices regarding the number of clusters, group membership is determined using inferential tools. In Phase 1, we compare the transition probabilities of two TPMs using the following Wald statistic:
\begin{equation}
W=(\bm{A \gamma})^\top(\bm{A \Lambda A}^\top)^{-1}(\bm{A \gamma}), \label{eq:wald}
\end{equation}
where $\bm{\gamma}$ contains the unconstrained transition probabilities of the two TPMs whose equality is being tested. For example, in the two-state case, $\bm{\gamma}=(p_{11},p_{22},q_{11},q_{22})^\top$ contains the four free transition probabilities of the two matrices.

The matrix $\bm{\Lambda}$ is a block-diagonal matrix containing the covariance matrices of the two sets of estimated transition probabilities.\footnote{See Appendix \ref{covest} for further details on the estimation of the covariance matrix of MS autoregressions.} The matrix $\bm{A}$ specifies the linear restrictions under the null hypothesis. In the two-state case, it is given by
\[
\bm{A}=\left[
\begin{array}{rrrr}

1&0&-1&0\\

0&1&0&-1 \end{array}
\right].
\]
Under the null hypothesis of equality of the two TPMs, the Wald statistic is asymptotically distributed as a chi-square random variable with 2 degrees of freedom. More generally, for a $J$-state Markov chain, the number of independent restrictions to be tested, and hence the degrees of freedom of the asymptotic chi-square distribution, is $J(J-1)$. If some transition probabilities are fixed at zero, the corresponding elements and restrictions are adjusted accordingly.\footnote{When a transition probability is not statistically significant, even at a relatively high significance level (e.g., 10\%), we suggest setting it to zero. This avoids including poorly estimated transition probabilities, whose high estimation variance could adversely affect the Wald test. Once a transition probability is fixed at zero, it is treated as a known parameter and excluded from the vector of free parameters entering the Wald statistic and, consequently, from the corresponding restrictions in the matrix $\bm{A}$. The Wald test is then performed on the reduced parameter space, preserving its standard asymptotic chi-square distribution under the usual regularity conditions \citep[see also][]{HamiltonLin:1996}.}


In Phase 2, as discussed below, the competing models could be compared through a likelihood-based information criterion (e.g., BIC) to determine which model provides the most appropriate description of the data.

\subsection{The Algorithm} \label{sec:alg}

The proposed algorithm consists of the following steps:

\medskip 

\noindent\textbf{Phase 1: Identifying series with the same TPM}
\begin{enumerate}
    \item Estimate $K$ univariate MS models with $J$ states and obtain the regime inference for each series from the corresponding smoothed probabilities in (\ref{eq:sp}).
    \item Compute the Frobenius distance (\ref{eq:fd}) between each pair of estimated TPMs.
    \item Consider the pair of series with the smallest Frobenius distance and test the equality of their TPMs using the Wald statistic (\ref{eq:wald}).\footnote{In the Monte Carlo experiment and the subsequent empirical application, we consider a nominal size equal to 0.05.}
    \item If the null hypothesis of equality is not rejected, assign the two series to the same cluster.
    \item Move to the next pair with the smallest Frobenius distance. If one or both series already belong to a cluster, compare the TPMs of the two most distant series across the corresponding clusters, following the complete linkage criterion.
    \item Continue this procedure until all pairwise distances have been considered.

    \medskip

\noindent\textbf{Phase 2: Identifying series with similar regime inferences}

    \medskip
    \item For each cluster identified in Phase 1, compute the Hamming distance between each pair of regime sequences, obtained from the corresponding smoothed probabilities.
    \item Consider the pair of series with the smallest Hamming distance and estimate two competing specifications: an MS($J$)-DVAR($p$) model with a single common latent Markov chain, and an HMS($J$)-AR($p$) model with two independent latent Markov chains.
    \item If the specification with a single common Markov chain is preferred according to the likelihood-based criterion, assign the two series to the same cluster; otherwise, move to the next pair.
    \item Consider the next pair with the smallest Hamming distance. If one or both series already belong to a cluster, estimate the two specifications described in Step 8 for the two most distant series across the corresponding clusters, following the complete linkage criterion.
    \item Continue this procedure until all pairwise distances have been considered.

\end{enumerate}
A few points are worth highlighting.

The algorithm is computationally feasible and can be applied even when the number of series is relatively large. Indeed, following \citet{Maharaj:2000}, Phase 1 relies on univariate models, which are estimated only once, at the beginning of the procedure (Step 1).

To compare regime inferences in Phase 2, regime labels must have a consistent interpretation across the selected time series. This is ensured by imposing suitable identifying restrictions on the regime-dependent parameters of the univariate MS models. For example, in our empirical application (see  Section \ref{sec:appl}), we impose an ordering restriction such that the variance in regime 1 is higher than that in regime 2 for every series. This ensures that the same regime label corresponds to the same qualitative feature across series, making the comparison of inferred regime sequences meaningful.

In Step 8, we consider a restricted MS-VAR specification, since cross-lag dependencies between the two series are excluded. In particular, each equation includes only the lagged values of the corresponding series, while the two series share a common latent Markov chain. This specification is compared with the homogeneous MS-AR model, in which the two series are driven by independent Markov chains sharing the same TPM.

\section{Monte Carlo Evaluation} \label{sec:MC}
To evaluate the performance of the proposed algorithm, we designed 10 different data-generating processes (DGPs), each involving 20 time series and representing two- and three-state MS-AR(1) models. For each DGP, we considered three different sample sizes, $T=100$, $250$, and $500$, resulting in 30 experimental settings. Each setting consists of 1,000 Monte Carlo replications.

Below, we briefly describe the 10 DGPs, using the notation introduced in equation (\ref{ms_ar}). The symbol $K_g$ denotes the number of series belonging to group $g$ in terms of their regime inference; within each such group, all series sharing the same TPM are assumed to have the same state at each time point. More generally, $K_{gh}$ denotes the number of series belonging to group $g$ in terms of their TPM (as identified in Phase 1 of the algorithm) and to group $h$ in terms of their state inference (as identified in Phase 2). The transition probabilities associated with different TPMs are denoted by $p_{ij}$, $q_{ij}$, and $\pi_{ij}$.

\smallskip

\begin{itemize}
\item {\bf DGP1}:  2 states, 2 groups; $K_1=10$, $K_2=10$; $\mu_1=0$, $\mu_2=2$, $\phi=0.5$, $\sigma=0.5$,
 $p_{11}=0.9$, $p_{22}=0.9$, $q_{11}=0.7$, $q_{22}=0.7$.
\item {\bf DGP2}: 2 states, 2 groups; $K_1=10$, $K_2=10$; $\mu_1=0$, $\mu_2=2$, $\phi=0.5$, $\sigma=0.5$, $p_{11}=0.7$, $p_{22}=0.9$, $q_{11}=0.7$, $q_{22}=0.7$.
\item {\bf DGP3}:  2 states, 2 groups; $K_1=10$, $K_2=10$; $\mu_1=0$, $\mu_2=2$, $\phi=0.5$, $\sigma=0.5$, $p_{11}=0.7$, $p_{22}=0.9$, $q_{11}=0.9$, $q_{22}=0.9$.

\item {\bf DGP4}: 3 states, 2 groups; $K_1=10$, $K_2=10$; $\mu_1=-2$, $\mu_2=0$, $\mu_3=2$, $\phi=0.5$, $\sigma=0.5$,
 $p_{11}=0.8$, $p_{12}=0.1$, $q_{11}=0.6$, $q_{12}=0.2$,
$p_{21}=0.1$, $p_{22}=0.8$, $q_{21}=0.2$, $q_{22}=0.6$,
$p_{31}=0.1$, $p_{32}=0.1$, $q_{31}=0.2$, $q_{32}=0.2$.

\item {\bf DGP5}: 3 states, 2 groups; $K_1=10$, $K_2=10$; $\mu_1=-2$, $\mu_2=0$, $\mu_3=2$, $\phi=0.5$, $\sigma=0.5$,
 $p_{11}=0.5$, $p_{12}=0.3$, $q_{11}=0.3$, $q_{12}=0.5$, 
$p_{21}=0.4$, $p_{22}=0.4$, $q_{21}=0.1$, $q_{22}=0.5$,
$p_{31}=0.2$, $p_{32}=0.4$, $q_{31}=0.2$, $q_{32}=0.1$.

	\item {\bf DGP6}:  2 states, 3 groups; $K_1=7$, $K_2=7$, $K_3=6$; $\mu_1=0$, $\mu_2=2$, $\phi=0.5$, $\sigma=0.5$,  $p_{11}=0.9$, $p_{22}=0.9$, $q_{11}=0.75$, $q_{22}=0.75$, $\pi_{11}=0.6$, $\pi_{22}=0.6$.

	\item {\bf DGP7}: 3 states, 3 groups; $K_1=7$, $K_2=7$, $K_3=6$;  $\mu_1=-2$, $\mu_2=0$, $\mu_3=2$, $\phi=0.5$, $\sigma=0.5$, $p_{11}=0.8$, $p_{12}=0.1$, $q_{11}=0.65$, $q_{12}=0.2$, $\pi_{11}=0.5$, $\pi_{12}=0.3$,	
	$p_{21}=0.1$, $p_{22}=0.8$, $q_{21}=0.2$, $q_{22}=0.6$,  $\pi_{21}=0.3$, $\pi_{22}=0.5$,	
	$p_{31}=0.1$, $p_{32}=0.1$, $q_{31}=0.2$, $q_{32}=0.2$,  $\pi_{31}=0.3$, $\pi_{32}=0.4$.

	\item {\bf DGP8}: 2 states, 12 groups; $K_{1h} = 1$, $K_{2h} = 1$ ($h=1,\dots,5$), $K_{16}=5$, $K_{26} =5$; $\mu_1=0$, $\mu_2=2$, $\phi=0.5$, $\sigma=0.5$, $p_{11}=0.9$, $p_{22}=0.9$, $q_{11}=0.7$, $q_{22}=0.7$

	\item {\bf DGP9}: 2 states, 4 groups; $K_{11}=5$, $K_{12}=5$, $K_{21}=5$, $K_{22}=5$;  $\mu_1=0$, $\mu_2=2$, $\phi=0.5$, $\sigma=0.5$, $p_{11}=0.9$, $p_{22}=0.9$, $q_{11}=0.7$, $q_{22}=0.7$.

 \item {\bf DGP10}: 3 states, 4 groups; $K_{11}=5$, $K_{12}=5$, $K_{21}=5$, $K_{22}=5$;  $\mu_1=-2$, $\mu_2=0$, $\mu_3=2$, $\phi=0.5$, $\sigma=0.5$,  $p_{11}=0.8$, $p_{12}=0.1$, $q_{11}=0.6$, $q_{12}=0.2$,	
	$p_{21}=0.1$, $p_{22}=0.8$, $q_{21}=0.2$, $q_{22}=0.6$,	
	$p_{31}=0.1$, $p_{32}=0.1$, $q_{31}=0.2$, $q_{32}=0.2$.

\end{itemize}
For each replication of each DGP, we apply the proposed algorithm and compare the resulting clustering with the true classification used to generate the data. The comparison is based on the Adjusted Rand Index (ARI) proposed by \citet{Hubert_Arabie:1985}. The ARI is equal to 1 when the two classifications agree perfectly, while a value of 0 corresponds to the expected agreement under random classification. It can also take negative values when the agreement is lower than would be expected by chance, although this occurs relatively rarely in practice.

\begin{table}[t!]
	\caption{ARI summary statistics for the 10 DGPs and three different sample sizes.}
  \label{tab:rand}
	\resizebox{\textwidth}{!}{\begin{tabular}{l|cccccc|cccccc|cccccc|} 
			\hline
			{DGP}&\multicolumn{18}{c|}{{ARI Clust.-True Groups}}\\ 
			& \multicolumn{6}{c|}{{$T=100$}} & \multicolumn{6}{c|}{{$T=250$}}& \multicolumn{6}{c|}{{$T=500$}} \\
			& {Min.} & {Q1} & {Q2} &  {Q3} & {Max.} & {\#Fails} & {Min.} & {Q1} & {Q2} & {Q3} & {Max.} &{\#Fails} &{Min.} & {Q1} & {Q2}& {Q3} & {Max.} & {\#Fails} \\
DGP1  &0.645&1.000&1.000&1.000&1.000&19&1.000&1.000&1.000&1.000&1.000&0&1.000&1.000&1.000&1.000&1.000&0	\\							
DGP2   &0.830&1.000&1.000&1.000&1.000&31&1.000&1.000&1.000&1.000&1.000&0&1.000&1.000&1.000&1.000&1.000&0	\\							
DGP3   &0.776&1.000&1.000&1.000&1.000&54&1.000&1.000&1.000&1.000&1.000&0&1.000&1.000&1.000&1.000&1.000&0	\\							
DGP4   &0.656&1.000&1.000&1.000&1.000&74&1.000&1.000&1.000&1.000&1.000&0&1.000&1.000&1.000&1.000&1.000&0	\\							
DGP5   &0.568&1.000&1.000&1.000&1.000&189&0.905&1.000&1.000&1.000&1.000&1&1.000&1.000&1.000&1.000&1.000&0	\\							
DGP6   &0.840&1.000&1.000&1.000&1.000&31&0.922&1.000&1.000&1.000&1.000&1&1.000&1.000&1.000&1.000&1.000&0	\\							
DGP7  &0.752&1.000&1.000&1.000&1.000&101&1.000&1.000&1.000&1.000&1.000&0&1.000&1.000&1.000&1.000&1.000&0	\\							
DGP8  &0.729&1.000&1.000&1.000&1.000&63&0.807&1.000&1.000&1.000&1.000&19&0.807&1.000&1.000&1.000&1.000&11	\\							
DGP9  &0.899&1.000&1.000&1.000&1.000&42&0.934&1.000&1.000&1.000&1.000&5&1.000&1.000&1.000&1.000&1.000&0	\\							
DGP10  &0.826&1.000&1.000&1.000&1.000&117&1.000&1.000&1.000&1.000&1.000&0&1.000&1.000&1.000&1.000&1.000&0\\

			\bottomrule
	\end{tabular}}
	\footnotesize{\textbf{Note}: The DGPs are illustrated in Section \ref{sec:MC}. For each case, 1000 Monte Carlo experiments were considered. The summary statistics are the minimum (Min), first quartile (Q1), median (Q2), third quartile (Q3), maximum (Max) of the ARI, and the number of failures (\#Fails) for each set of Monte Carlo experiments. The ARI compares the classification obtained by the proposed clustering algorithm and the correct classification used to simulate the series.}
\end{table} 

Table \ref{tab:rand} reports summary statistics for the ARI distribution in each experimental setting, including the five-number summary (minimum, first quartile, median, third quartile, and maximum) and the number of replications in which the algorithm failed to recover the true classification (\#Fails). Overall, the results are very encouraging: in every experimental setting, at least 75\% of the replications yield the correct classification, as indicated by a first quartile equal to 1.

For $T=100$, all DGPs exhibit some misclassification, with the problem being more pronounced in the three-state settings (DGP4, DGP5, DGP7, and DGP10). As expected, performance improves substantially as the sample size increases. For $T=250$, only four DGPs exhibit misclassification: DGP5, which involves three states, and DGP6, DGP8, and DGP9, which involve two states but more than two groups. The number of failures is very limited in DGP5 and DGP6, with only one occurrence in each case. DGP8 exhibits the largest number of failures (19 out of 1,000 replications), although this still represents less than 2\% of the replications. Finally, for $T=500$, the algorithm recovers the true classification in all replications except for DGP8, where 11 failures are recorded out of 1,000 replications. This is arguably the most challenging setting, as it involves 12 groups.

Overall, the proposed algorithm performs very well across a range of DGPs, including relatively complex clustering structures such as DGP8. These results suggest that the two-stage classification procedure, which separately identifies common TPMs and similar regime inferences, can achieve a high degree of accuracy. The improvement in performance as the sample size increases also provides encouraging evidence of the algorithm's ability to recover the underlying clustering structure.


\section{An Illustrative Example: US Stocks and Bonds}\label{sec:appl}
An interesting application of the proposed procedure is the joint analysis of stock and bond returns, with particular emphasis on their regime dynamics and conditional variances. Given the strong correlations often observed among financial instruments, one might expect their regime-switching dynamics to be similar. However, similarity in the underlying transition dynamics does not necessarily imply similar regime inferences. As highlighted by \citet{Guidolin:2006}, although well-defined hidden regimes can be identified in the univariate distributions of stock and bond returns, the correspondence between the regimes of different financial series is often weak.

We consider the returns of major US stock indices and changes in Treasury yields at different maturities over the period February 1992--December 2019. The dataset consists of monthly observations, with 335 observations for each series.\footnote{Stock index data were downloaded from Yahoo Finance, while Treasury yield data were obtained from FRED.} The seven stock indices are the Dow Jones Industrial Average (DJI), Standard \& Poor's 500 (GSPC), NASDAQ Composite (IXIC), NYSE Composite (NYA), Russell 3000 (RUA), Nasdaq 100 (NDX), and FT Wilshire 5000 (W5000). Treasury yields are considered at maturities of 1 (GS1), 2 (GS2), 3 (GS3), 5 (GS5), and 10 (GS10) years. \citet{Catania:2026} uses a bivariate series to develop a multi-chain MS-VAR model with six independent Markov chains. Our procedure provides a complementary approach, as it can help identify an appropriate structure among alternative specifications involving common or independent Markov chains.

\begin{table}[t!]
\centering
\caption{BIC values for three univariate models. The best-performing model for each series is in bold.} \label{tab:bic}
\begin{tabular}{rrrr}
  \hline
Ticker & AR(1) & MS(2)-AR(1) & MS(3)-AR(1) \\ 
  \hline
 GS10 & 6.495 & \bf{6.394} & 6.485 \\ 
  GS5 & 7.190 & \bf{6.913} & 7.030 \\ 
  GS3 & 7.572 & \bf{7.180} & 7.298 \\ 
  GS2 & 7.617 & \bf{7.215} & 7.320 \\ 
  GS1 & 7.700 & 7.167 & \bf{7.162} \\ 
  DJI & 5.678 & \bf{5.622} & 5.693 \\ 
  GSPC & 5.702 & \bf{5.558} & 5.621 \\ 
  IXIC & 6.557 & \bf{6.333} & 6.409 \\ 
  NYA& 5.687 & \bf{5.561} & 5.617 \\ 
  RUA& 5.742 & \bf{5.603} & 5.655 \\ 
  NDX &6.748 & \bf{6.494} & 6.571 \\ 
  W5000 & 5.751 & \bf{5.613} & 5.664 \\
   \hline
\end{tabular}
\end{table}
Before applying the proposed procedure, we first assess whether a Markov-Switching specification is appropriate for the dataset and determine the number of states in the Markov chain governing the dynamics of each series. To this end, we compare three univariate models for each series: an AR(1) model without regime switching, an MS(2)-AR(1) model, and an MS(3)-AR(1) model. The models are compared using the Bayesian Information Criterion (BIC; \citealp{Schwarz:1978}). The results, reported in Table \ref{tab:bic}, show that the BIC selects the two-state model for all series except GS1, for which the three-state model is marginally preferred. However, the difference between the BIC values of the MS(2)-AR(1) and MS(3)-AR(1) models for GS1 is very small (0.005), and is the smallest difference observed across all series. For this reason, and to ensure comparability across the series, we adopt a two-state specification throughout the analysis.

\begin{table}[ht]
	\caption{\footnotesize{Estimates of the parameters of the 12 univariate MS(2)-AR(1) models. Sample period: 1992:02--2019:12. Standard errors are reported in parentheses.}}\label{tab:unest}
	\centering
\resizebox{\textwidth}{!}{\begin{tabular}{rrrrrrrrrrrrr}
		\hline
Ticker	&GS10& GS5& GS3&  GS2&   GS1&  DJI &  GSPC& IXIC&  NYA&  RUA& NDX & W5000\\
\hline
$\mu_1$ & -0.572 & -0.753 & -1.089 & -1.391 & -1.360 & 0.104 & 0.159 & -0.986 & -0.019 & 0.133 & -0.095 & 0.121 \\
& (1.126) & (1.274) & (1.389) & (1.381) & (1.598) & (0.538) & (0.528) & (1.407) & (0.587) & (0.565) & (1.328) & (0.573) \\
$\mu_2$ & -0.358 & -0.272 & 0.065 & 0.268 & 0.570 & 1.101 & 1.073 & 1.292 & 1.036 & 1.107 & 1.384 & 1.113 \\
& (0.385) & (0.545) & (0.624) & (0.673) & (0.657) & (0.180) & (0.163) & (0.273) & (0.168) & (0.170) & (0.258) & (0.174) \\
$p_{11}$ & 0.964 & 0.982 & 0.979 & 0.970 & 0.945 & 0.955 & 0.969 & 0.963 & 0.963 & 0.969 & 0.975 & 0.969 \\
& (0.022) & (0.013) & (0.017) & (0.020) & (0.024) & (0.024) & (0.020) & (0.034) & (0.019) & (0.020) & (0.023) & (0.020)\\
$p_{22}$ & 0.976 & 0.982 & 0.978 & 0.970 & 0.949 & 0.964 & 0.970 & 0.990 & 0.966 & 0.970 & 0.990 & 0.970 \\
& (0.018) & (0.011) & (0.012) & (0.014) & (0.020) & (0.022) & (0.016) & (0.007) & (0.019) & (0.016) & (0.009) & (0.016) \\
$\phi_1$ & 0.202 & 0.158 & 0.129 & 0.090 & 0.199 & 0.021 & 0.071 & 0.096 & 0.120 & 0.095 & 0.094 & 0.100 \\
& (0.089) & (0.090) & (0.087) & (0.084) & (0.064) & (0.088) & (0.077) & (0.120) & (0.078) & (0.077) & (0.098) & (0.078) \\
$\phi_2$ & 0.249 & 0.384 & 0.431 & 0.470 & 0.562 & -0.165 & -0.175 & -0.038 & -0.173 & -0.175 & -0.087 & -0.157 \\
& (0.075) & (0.072) & (0.071) & (0.067) & (0.056) & (0.085) & (0.080) & (0.066) & (0.082) & (0.081) & (0.062) & (0.082) \\
$\sigma^2_1$ & 74.228 & 146.901 & 211.145 & 217.990 & 241.973 & 27.718 & 28.441 & 113.174 & 28.043 & 29.630 & 120.153 & 30.011 \\
& (10.029) & (17.058) & (21.727) & (23.202) & (14.826) & (3.890) & (3.624) & (23.956) & (3.087) & (3.727) & (21.207) & (3.799) \\
$\sigma^2_2$ & 15.148 & 19.366 & 19.994 & 18.862 & 13.116 & 6.510 & 4.829 & 17.191 & 5.170 & 5.130 & 17.996 & 5.214 \\
& (1.880) & (2.206) & (2.314) & (2.355) & (1.522) & (0.931) & (0.681) & (1.798) & (0.726) & (0.704) & (1.586) & (0.725) \\
\hline
Loglik	& -1041.572& -1128.302& -1172.836& -1178.832& -1170.787&  -912.745&  -902.116 & -1031.385&  -902.465& -909.532& -1058.389&  -911.165 \\
\hline
	
	\end{tabular}}
\end{table}
The 12 estimated univariate MS(2)-AR(1) models provide the starting point for the algorithm described in Section \ref{sec:algorithm}. Their parameter estimates are reported in Table \ref{tab:unest}. The regime-dependent means, $\mu_1$ and $\mu_2$, and variances, $\sigma_1^2$ and $\sigma_2^2$, provide an initial characterization of the two regimes. In particular, the estimated variances indicate that regime 1 is associated with higher volatility, whereas regime 2 is associated with lower volatility. The estimated means also differ across regimes, although their interpretation depends on the type of financial series considered. For stock returns, for example, the estimates generally point to higher mean returns in regime 2. More broadly, the estimates suggest that the distinction between the two regimes is strongly associated with differences in volatility. Finally, the estimated transition probabilities, $p_{11}$ and $p_{22}$, are similar across the series: the former ranges from 0.945 to 0.982, while the latter ranges from 0.949 to 0.990. These values indicate a high degree of persistence in both regimes.

\begin{figure}[ht]
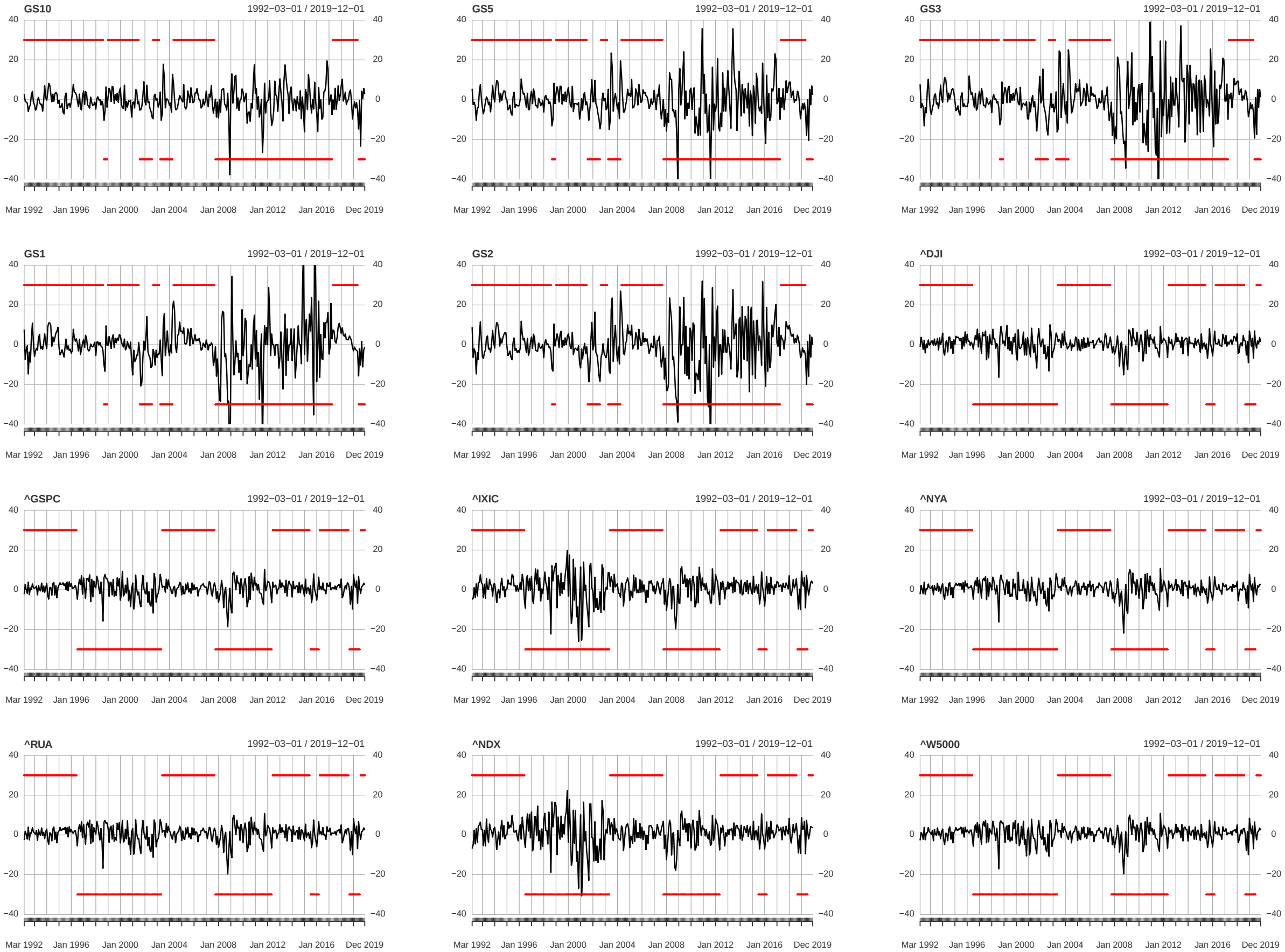

\caption{\footnotesize{Time series (black lines) and corresponding inferred states (red dots) obtained from the univariate MS(2)-AR(1) models. The lower dots represent state 1, and the upper dots represent state 2. Sample period: 1992:02--2019:12.}}\label{fig:infuni}
	\centering
	\begin{tabular}{ccc}
\includegraphics[page=2, width=2in,height=\textheight]{univ_bond.pdf} & \includegraphics[page=4,  width=2in,height=\textheight]{univ_bond.pdf} & \includegraphics[page=6,  width=2in,height=\textheight]{univ_bond.pdf} \\
\includegraphics[page=8,  width=2in,height=\textheight]{univ_bond.pdf}&\includegraphics[page=10,  width=2in,height=\textheight]{univ_bond.pdf} & \includegraphics[page=2,  width=2in,height=\textheight]{univ_stock.pdf} \\
\includegraphics[page=4,  width=2in,height=\textheight]{univ_stock.pdf} & \includegraphics[page=6,  width=2in,height=\textheight]{univ_stock.pdf} & \includegraphics[page=8, width=2in,height=\textheight]{univ_stock.pdf} \\										\includegraphics[page=10,  width=2in,height=\textheight]{univ_stock.pdf} & \includegraphics[page=12,  width=2in,height=\textheight]{univ_stock.pdf} & \includegraphics[page=14,  width=2in,height=\textheight]{univ_stock.pdf} \\
	\end{tabular} 
\end{figure}

The regime inferences obtained from the univariate models provide further insight into the dynamics of the series, as illustrated in Figure \ref{fig:infuni}. The inferred regimes appear relatively similar within the group of Treasury series and within the group of stock indices, but differ between the two categories. In both cases, regime classification seems to be driven more by changes in volatility than by changes in the level of the series. For Treasury yields, regime 2 prevails over a relatively long period at the beginning of the sample (approximately 1992 to mid-1999), while regime 1 is prevalent between 2008 and 2017. A broadly similar pattern can be observed for stock returns, although the timing and duration of the inferred regimes differ. In particular, regime 2 between 2003 and mid-2007 appears to be common to all the series.

Several economic and financial events may help interpret these patterns. The early and mid-1990s were part of the period subsequently known as the Great Moderation, characterized by relatively stable inflation and macroeconomic activity. This broad environment may help explain the prevalence of a low-volatility regime in both stock and Treasury markets. The period also included strong economic growth and the long US expansion of the 1990s. At the same time, the Asian financial crisis in 1997 and the Russian default and LTCM crisis in 1998 affected financial markets, potentially contributing to differences between the behavior of stock returns and changes in Treasury yields.

The high-volatility regime observed in the period following 2008 may also be associated with several major events:
\begin{itemize}
    \item the Global Financial Crisis and the Great Recession;
    \item the Federal Reserve's unconventional monetary policies and quantitative easing;
    \item the subsequent normalization of monetary policy;
    \item the 2013 taper tantrum, which triggered a sharp repricing of longer-term Treasury yields;
    \item uncertainty surrounding the timing and pace of the subsequent monetary-policy tightening cycle.
\end{itemize}
The exceptional uncertainty surrounding monetary policy and the future path of interest rates may have affected Treasury markets for a longer period than stock markets, potentially accounting for some of the differences in the inferred regimes.

Finally, the period from approximately 2003 to 2007 is generally regarded as part of the Great Moderation, with relatively low macroeconomic volatility, stable inflation, and a prolonged economic expansion. These conditions may help explain the common identification of a low-volatility regime across stock and Treasury series during this period.

Applying the proposed clustering algorithm to the 12 series yields the results reported in Table \ref{tab:clust}. Phase 1 identifies a common TPM for all series. Phase 2, in contrast, distinguishes two groups with different regime inferences: Treasury bonds (Group 1) and stock indices (Group 2). Thus, although the estimated transition dynamics are sufficiently similar to support a common TPM, the inferred regime sequences differ systematically between the two categories of financial series.

\begin{table}[t!]
	\centering
	\caption{\footnotesize{Clusters identified by the algorithm described in Section \ref{sec:algorithm}. Labels 1 and 2 denote the groups identified in the two phases of the procedure.}\label{tab:clust}}
	\resizebox{\textwidth}{!}{\begin{tabular}{l|cccccccccccc} \hline
			Ticker	&GS10& GS5& GS3&  GS2&   GS1&  DJI  &  GSPC& IXIC&  NYA&  RUA& NDX & W5000\\ \hline
            Phase 1: TPM	& 1 &   1 &  1  &   1  &  1 & 1 &  1  &  1  &  1  &   1 & 1 &1   \\ \hline
			Phase 2: Regime	& 1 &   1 &  1  &   1  &  1 & 2 &  2  &  2  &  2  &   2 & 2 &2   \\
		
			\hline
	\end{tabular}}
\end{table}

\begin{table}[ht]
			\caption{\footnotesize{Parameter estimates for the final HB(2)-MS(2)-DVAR(1) model for the five US Treasury series and seven stock indices. Sample period: 1992:02--2019:12. Standard errors are reported in parentheses. }\label{tab:estmult}}
	\centering
\resizebox{\textwidth}{!}{\begin{tabular}{rrrrrrrrrrrrr}
		\hline
Ticker &GS10& GS5& GS3& GS2& GS1& DJI & GSPC& IXIC& NYA& RUA& NDX & W5000 \\
\hline
$\mu_1$ & -0.216 & -0.259 & -0.290 & -0.474 & -0.411 & 0.074 & -0.194 & -0.447 & -0.235 & -0.253 & -0.205 & -0.269 \\
& (1.140)& (1.623)& (1.859)& (1.826)& (2.145)& (1.100)& (1.161) & (1.946) & (1.186) & (1.177) & (2.106) & (1.190) \\
$\mu_2$ & -0.447 & -0.361 & -0.228 & -0.060 & 0.280 & 0.865 & 0.926 & 1.271 & 0.816 & 0.961 & 1.413 & 0.969 \\
& (0.386) & (0.444) & (0.475) & (0.492) & (0.493) & (0.277) & (0.292) & (0.379) & (0.311) & (0.307) & (0.378) & (0.308)\\
$\phi_1$ & 0.114 & 0.089 & 0.069 & 0.048 & 0.106 & 0.009 & 0.025 & 0.031 & 0.053 & 0.043 & 0.000 & 0.048 \\
& (0.073) & (0.060) &(0.063) & (0.041) & (0.034)& (0.086) & (0.067) & (0.065) & (0.067) & (0.033) & (0.036) & (0.040) \\
$\phi_2$ & 0.060 & 0.076 & 0.085 & 0.089 & 0.151 & -0.050 & -0.022 & 0.012 & 0.003 & -0.007 & -0.022 & -0.001 \\
& (0.056) & (0.063) & (0.048) & (0.031) & (0.030) & (0.071) & (0.072) & (0.084) & (0.042) & (0.035) & (0.031) & (0.031) \\
$\sigma^2_1$ & 69.060 & 150.629 & 227.772 & 236.574 & 267.940 & 29.868 & 30.643 & 90.430 & 27.204 & 31.094 & 115.466 & 31.496 \\
& (14.864) & (35.172) & (49.088) & (51.402) & (38.805) & (7.972) & (9.353) & (27.282) & (7.615) & (9.391) & (32.303) & (9.975) \\
$\sigma^2_2$ & 14.519 & 20.193 & 23.725 & 25.319 & 21.196 & 10.498 & 10.582 & 17.599 & 11.682 & 11.298 & 19.192 & 11.334 \\
& (1.910) & (2.496) & (2.782) & (2.808) & (2.397) & (1.133) & (1.116) & (2.121) &(1.208) & (1.201) & (2.357) & (1.204) \\
\hline
$p_{11}$ & 0.920 & (0.019) & $p_{22}$ & 0.960 & (0.014) & Loglik & -6617.327 & & & & & \\

	\hline	\end{tabular}}
\end{table}

\begin{figure}[ht]
\caption{\footnotesize{Time series (black lines) and corresponding inferred states (red dots) obtained from the multivariate HB(2)-MS(2)-DVAR(1) model. The lower dots represent state 1, and the upper dots represent state 2. Sample period: 1992:02--2019:12.}}\label{fig:multiinf}
\centering
\begin{tabular}{cc}
\includegraphics[width=3in,height=\textheight]{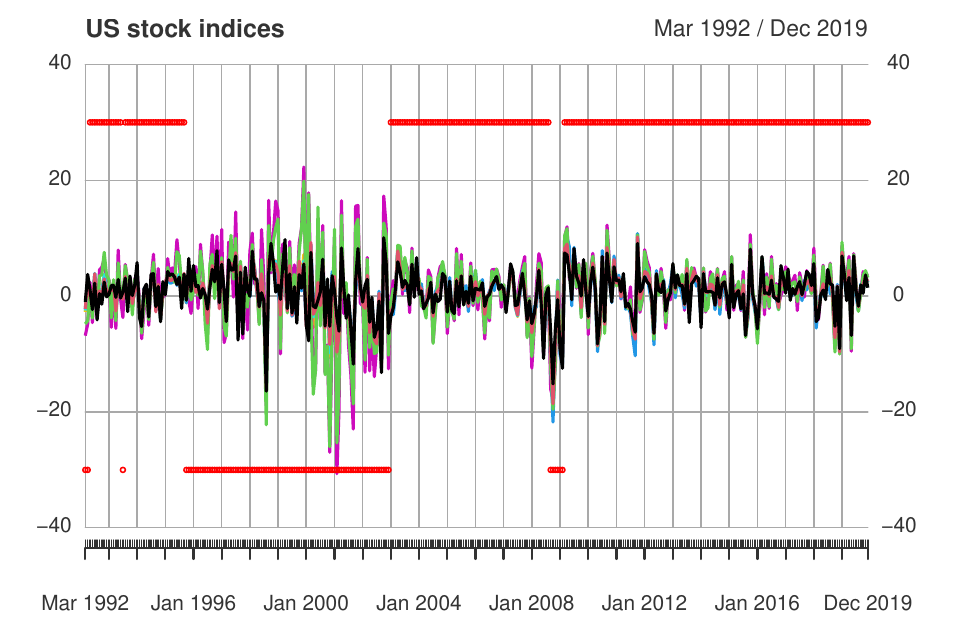} & \includegraphics[width=3in,height=\textheight]{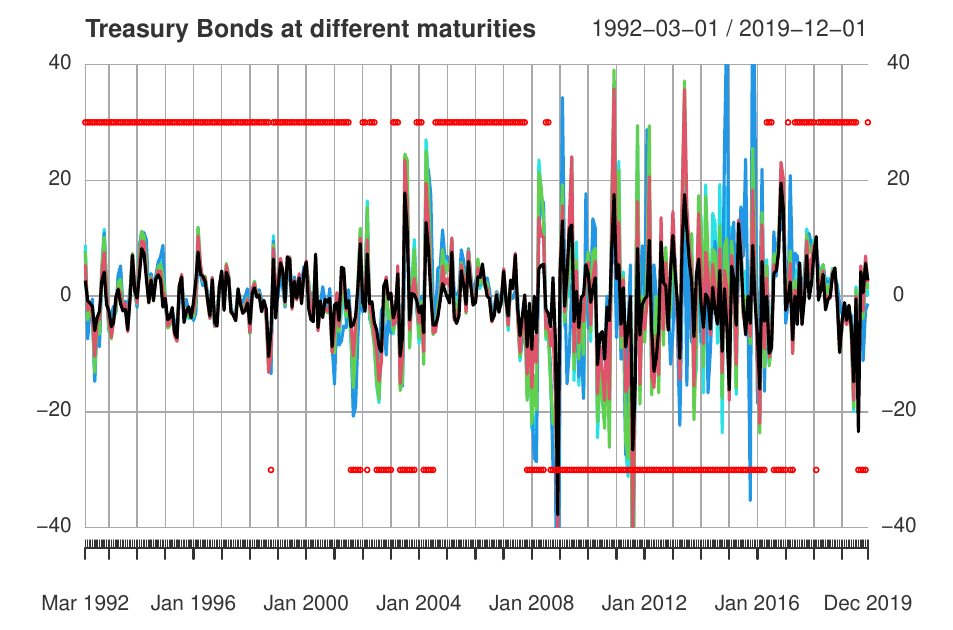}
\end{tabular}
\end{figure}

The final specification suggested by the procedure is an HB(2)-MS(2)-DVAR(1) model with two independent Markov chains, one for each group of series. The parameter estimates are reported in Table \ref{tab:estmult}.\footnote{For space reasons, pairwise covariances are omitted. They are available upon request.} The parameter estimates differ slightly from those obtained in the univariate models, partly because the multivariate specification accounts for the covariance structure of the innovations. The estimated TPM is consistent with the univariate results. Moreover, the inferred regimes for the two groups of series are consistent with the patterns identified in the univariate analysis, as illustrated in Figure \ref{fig:multiinf}.

\section{Final Remarks} \label{sec:concl}
Increasing computational power, the growing availability of large datasets, and the stronger interactions and co-movements among variables, particularly in financial applications, have fostered the development and use of multivariate models for data analysis and interpretation. The estimation of such models, however, requires feasible specifications with a limited number of unknown parameters. In particular, MS models provide a convenient framework for describing time series subject to abrupt changes in their dynamics, with regime transitions governed by an ergodic Markov chain. Extending these models to the multivariate setting often involves imposing a common latent regime across all series. Although this restriction offers clear computational advantages, it may be overly restrictive. We further remark that a common TPM implies that the series share the same parametric representation of regime transitions but does not necessarily imply that they share the same regime inferences.

The clustering algorithm proposed in this paper addresses this issue by seeking a balance between the parsimony and flexibility of multivariate MS models. It consists of two sequential phases. The first identifies groups of series sharing the same TPM, while the second further distinguishes, within each of these groups, series exhibiting similar regime inferences. This distinction allows the procedure to identify common transition dynamics without imposing, a priori, common underlying regimes across all series.

The procedure also provides a framework for identifying alternative multivariate MS specifications, including models with independent time series, a common TPM, Block MS-VAR models, and homogeneous specifications. These models differ in the restrictions imposed on their TPMs, while allowing the remaining parameters to vary across series. An interesting direction for future research would be to extend the procedure to identify additional common parameters, thereby achieving further parsimony while retaining flexibility in the model specification.

The performance of the proposed procedure depends on the correct specification of the underlying MS models and on the accuracy of regime inference. When an MS model provides a good fit to the data, the smoothed probabilities may be concentrated around zero and one, leading to relatively clear-cut regime classifications. Conversely, when these probabilities are more diffuse, regime classification becomes less certain, potentially affecting the subsequent comparison of inferred regime sequences.

In Phase 1, clustering relies on Wald tests of equality between TPMs. Consequently, the resulting classification depends, among other factors, on the ability of these tests to detect differences across transition probability matrices. The use of the Wald statistic is motivated by previous contributions investigating its performance in model-based clustering; see, for example, \citet{Maharaj:2000} and \citet{otr10}.

The proposed procedure is assessed through 30 Monte Carlo experimental settings, combining different data-generating processes and sample sizes. The results indicate that the algorithm performs well across a variety of scenarios, with classification accuracy generally improving as the sample size increases. The empirical application to US Treasury yields and stock indices provides an illustrative example of how the procedure can identify groups of series sharing a common TPM while exhibiting distinct regime inferences. The resulting classification also leads to a parsimonious multivariate model that captures the differences between the two groups.

Finally, closed-form expressions for the conditional maximization steps of the ECM algorithm employed to obtain the maximum likelihood estimates of the model parameters, together with analytical expressions for the first-order derivatives, are provided. These expressions make the estimation procedure computationally convenient and facilitate its implementation, particularly in the multivariate setting.
\section*{Acknowledgements} We thank the participants at the 9th Conference of the International Federation of Classification Societies
(July 2026, Milan, Italy). Luca Scaffidi Domianello acknowledges financial support from the PIACERI project LikeFree-BA-GRAPH (UPB 28722052159) of the University of Catania.


\newpage
\appendix
\section*{Appendices}
\section{Estimation Procedure}\label{est}
The clustering algorithm described in Section~\ref{sec:algorithm} relies on the estimation of univariate and multivariate MS models. In this Appendix, we describe the estimation of the B($G$)-MS($J$)-DVAR. Indeed, the  MS($J$)-AR and the MS($J$)-DVAR can be recovered as special cases. The former assumes $G=K$ and $K_g=1$ for $g=1,\dots,G$, while the latter $G=1$ and $K_1=K$.

Given a $K$-dimensional multivariate time series
$\{\bm{y}_t=(y_{1t},\dots,y_{Kt})^\top:t=1,\dots,T\}$,
suppose that its components can be partitioned into $G$ subvectors, so that
\[
\bm{y}_t=\left(\bm{y}_{1t}^\top,\dots,\bm{y}_{Gt}^\top
\right)^\top,
\]
where
\[
\bm{y}_{gt}=(y_{g1t},\ldots,y_{gK_gt})^\top,
\qquad g=1,\dots,G,
\]
$K_g$ denotes the dimension of the $g$th subvector, and
$K_1+\cdots+K_G=K$.

Under the assumption that the $G$ subvectors are independent, the likelihood function of the B($G$)-MS($J$)-DVAR(1) model can be written as
\begin{equation}\label{eq:likelihood_block}
{L}^B(\bm{\Theta}^{B})=f(\bm{y}_{T},\dots,\bm{y}_{1};\bm{\Theta}^{B})=\prod_{g=1}^G\prod_{t=1}^Tf(\bm{y}_{gt}|\mathcal{I}_{gt-1};\bm{\Theta}^{(g)}),
\end{equation}
where $\mathcal{I}_{gt-1}=\left\lbrace\bm{y}_{gt-1},\dots,\bm{y}_{g1}\right\rbrace$ collects the observations of the $g$th subvector up to time $t-1$, for $g=1,\dots,G$.\footnote{For simplicity, we consider a first-order diagonal VAR with switching parameters. Nevertheless, the extension to higher-order is straightforward. Moreover, we consider the likelihood conditional on the pre-sample value $\bm{y}_{g0}$. Accordingly, the likelihood for each block should formally be written as $f(\bm{y}_{gT},\dots,\bm y_{g1}\mid \bm{y}_{g0};\bm{\Theta}^{(g)})$, for $g=1,\dots,G$. The dependence on the vector of initial observations is omitted hereafter for brevity.}
Taking logarithms of \eqref{eq:likelihood_block} yields the log-likelihood function
\begin{equation}
\mathcal{L}^B(\bm{\Theta}^{B})=\sum_{g=1}^G\sum_{t=1}^T\mathrm{log} f(\bm{y}_{gt}|\mathcal{I}_{gt-1};\bm{\Theta}^{(g)}).   \label{eq:log_likelihood_block}
\end{equation}

The conditional density
\begin{equation}
    f(\bm{y}_{gt}|\mathcal{I}_{gt-1};\bm{\Theta}^{(g)}) \label{eq:cond_dens_bms_dvar}
\end{equation}
is recovered from the Hamilton filter, which is based on the following recursive equations, for $t=1,\dots,T$:
\begin{equation}
\begin{array}{ll}
\bm{\xi}_{gt|t}&= \dfrac{ \bm{\xi}_{gt|t-1}\odot\bm{\eta}_{gt}}{\left(\bm{\eta}_{gt}^\top \bm{\xi}_{gt|t-1}\right)}, \\
 \bm{\xi}_{gt+1|t}&=\bm{F}_g\bm{\xi}_{gt|t}, \end{array} \label{eq:AR_block_state}
\end{equation}
with initial condition $\bm{\xi}_{g1|0}=\mathrm{vec}\left[\mathrm{diag}(\bm{\rho}^{(g)})\bm{\Pi}^{(g)}\right]$, where $\bm{F}_g=\left[\mathrm{vec}\left(\bm{\Pi}^{(g)}\right)\otimes\bm{1}_{J^2}^\top\right]\odot\left(\bm{1}_{J}\otimes\bm{I}_{J}\otimes\bm{1}_{J}^\top\right)$.\footnote{The operator $\odot$ denotes the elementwise product, $\otimes$ is the Kronecker product, while $\bm{1}_J$ is a $ J\times 1$ vector of ones and $\bm{I}_{J}$ represents the $J \times J$ identity matrix.}
$\bm{\Pi}^{(g)}$ denotes the TPM of the Markov chain, while $\bm{\rho}^{(g)}$ is its initial distribution, which 
is a vector of
parameters to be estimated, satisfying $\sum_{j=1}^J\rho_j^{(g)}=1$ and $\rho_j^{(g)}\geq 0$, for $j=1,\dots,J$ and $g=1,\dots,G$. The vectors $\bm{\xi}_{gt|t-1}$ and $\bm{\xi}_{gt|t}$ contain the predicted and filtered probabilities. Their $m$th elements, with $m=(j-1)J+i$, are given by $\mathrm{Pr}(s_{gt}=j,s_{gt-1}=i|\mathcal{I}_{gt-1};\bm{\Theta}^{(g)})$, and $\mathrm{Pr}(s_{gt}=j,s_{gt-1}=i|\mathcal{I}_{gt};\bm{\Theta}^{(g)})$, respectively.
The conditional density of $\bm{y}_{gt}$ is therefore
\begin{equation}
f(\bm{y}_{gt}|\mathcal{I}_{gt-1};\bm{\Theta}^{(g)})=\bm{\eta}_{gt}^\top\bm{\xi}_{gt|t-1},
\end{equation}
where $\bm{\eta}_{gt}$ is an $M\times1$ vector,with $M=J^2$, whose $m$th element denotes the conditional density of $\bm{y}_{gt}$ given $\mathcal{I}_{gt-1}$, $s_{gt}=j$, and $s_{gt-1}=i$, namely, $
f(\bm{y}_{gt}\mid s_{gt}=j,s_{gt-1}=i,
\mathcal{I}_{gt-1};\bm{\alpha}^{(g)}).
$

Under the Gaussian assumption, this conditional density is specified as
\begin{align}\eta_{gmt}=\dfrac{1}{\left(2\pi\right)^{K_g/2}\lvert\bm{\Sigma}_j^{(g)}\lvert^{1/2}}&\mathrm{exp}\left\lbrace-\dfrac{1}{2}\left[ \bm{y}_{gt}-\bm{\mu}^{(g)}_j-\bm{\Phi}^{(g)}_{j}\left(\bm{y}_{gt-1}-\bm{\mu}^{(g)}_i\right) \right]^\top\bm{\Sigma}^{(g)}_j{^{-1}}\right.\nonumber\\
 &\left.\left[ \bm{y}_{gt}-\bm{\mu}^{(g)}_j-\bm{\Phi}^{(g)}_{j}\left(\bm{y}_{gt-1}-\bm{\mu}^{(g)}_i\right) \right]\right\rbrace.  \label{eq:ms_block_var_pdf}
\end{align}
The value of $\bm{\Theta}^{B}$ that maximizes the log-likelihood in \eqref{eq:log_likelihood_block} can be obtained either through an EM-based algorithm or by direct numerical maximization \citep{Hamilton89}. EM-based procedures are often preferred because they lead to iterative estimation schemes in which parameter updates can be obtained through relatively simple expressions, often in closed form. In this paper, we employ a variant of the EM algorithm, namely the ECM algorithm \citep[see][]{Meng:1993,Sexton:2000}, which belongs to the class of Generalized EM (GEM) algorithms \citep{Dempster77}.

In the B($G$)-MS($J$)-DVAR(1) model, the M-step of the standard EM algorithm does not generally admit a closed-form solution, owing to the interdependence of the estimates of $\bm{\mu}^{(g)}$, $\bm{\phi}_j^{(g)}$, and $\bm{\Sigma}_j^{(g)}$. Consequently, numerical maximization is typically required. However, as shown by \citet{Krolzig:1997}, the nonlinearity of the regression equation can be handled by maximizing the likelihood conditionally with respect to subsets of parameters. For instance, conditional on $\bm{\mu}^{(g)}$ and $\bm{\Sigma}_j^{(g)}$, the autoregressive parameters $\bm{\phi}_j^{(g)}$ can be obtained analytically, and analogous conditional maximization steps can be derived for the other parameters. This yields closed-form updates for the successive CM-steps, avoiding the need for numerical maximization.\footnote{Note that a specification with a switching intercept admits a closed-form M-step. However, the dynamics implied by this parameterization differ from those of the mean-adjusted specification considered in this paper. As shown by \citet{Krolzig:1997}, the latter can also be estimated through closed-form CM-steps, at the cost of a relatively small additional computational effort.} The next subsection describes the ECM algorithm in detail.

\subsection{ECM}\label{ECM}
Within an ECM framework, our subvectors of time series, $\left\lbrace\bm{y}_{gt}: g=1,\dots,G;t=1,\dots,T\right\rbrace$ are viewed as being incomplete, given that we do not know the regime membership and its evolution over time. For this purpose, let us define the hidden state-transition indicators for $t=1,\dots,T$, and $g=1,\dots,G$, as
 \begin{equation*}
 {\bm{\xi}}_{gt}=    \mathrm{vec}\begin{bmatrix}
{{\xi}}_{gt(11)} & \hdots & {{\xi}}_{gt(1j)} & \hdots& {{\xi}}_{gt(1J)}\\
\vdots & & \vdots & & \vdots \\
{{\xi}}_{gt(21)} & \hdots & {{\xi}}_{gt(2j)} & \hdots& {{\xi}}_{gt(2J)}\\
\vdots & & \vdots & & \vdots \\
{{\xi}}_{gt(J1)} & \hdots& {{\xi}}_{gt(2j)} & \hdots& {{\xi}}_{gt(JJ)}\\
\end{bmatrix},
 \end{equation*}
 where
\begin{equation}
{{\xi}}_{gt(ij)} =
\begin{cases} 
1 & \text{if} \ s_{gt}=j \ \text{and} \ s_{gt-1}=i \\ 
0 & \text{otherwise}
\end{cases}. 
\end{equation}
If we treat the unobservable state-transition indicators as missing data, the Complete-Data Log-Likelihood (CDLL) is the following
\begin{align}\label{eq:CDLL_block}
\mathcal{L}_c^{B}(\bm{\Theta}^{B})=&\sum_{g=1}^G\sum_{j=1}^{J}\xi^{(1)}_{g0j}\mathrm{log}\rho^{(g)}_j+\sum_{g=1}^G\sum_{t=1}^T\sum_{i=1}^{J}\sum_{j=1}^{J}\xi_{gt(ij)}\mathrm{log} p^{(g)}_{ij} \nonumber \\+
&\sum_{g=1}^G\sum_{t=1}^T\sum_{i=1}^{J}\sum_{j=1}^{J}\xi_{gt(ij)}\mathrm{log} f(\bm{y}_{gt}|s_{gt}=j,s_{gt-1}=i,\mathcal{I}_{gt-1}),
\end{align}
where
$\xi^{(1)}_{g0i}=\sum_{j=1}^{J}\xi_{g1(ij)}$, for $i=1,\dots,J$ and $g=1,\dots,G$, and the superscript (1) indicates that the distribution of the current regime is considered.\\
In the following, parameters and quantities specified as functions of the parameters labelled with a dot denote updates from the previous iteration, whereas those marked with two dots signify updates from the current iteration.\\
\noindent {\bf E-Step}:
In the E-step the quantities $\xi_{gt(ij)}$ and $\xi^{(1)}_{g0j}$ in \eqref{eq:CDLL_block} are replaced by their conditional expectations, given the full sample and the parameter values at the current iteration, $\dot{\bm{\Theta}}^{(g)}$. In particular, 
\begin{equation}
\ddot{\xi}_{gt(ij)}=\ddot{\xi}_{gtm}=\mathrm{Pr}(s_{gt}=j, s_{gt-1}=i|\mathcal{I}_{gT};\dot{\bm{\Theta}}^{(g)}),
\end{equation}
where $\mathcal{I}_{gT}$ denotes the information contained in the full sample for the $g$th subvector. These conditional expectations are computed using the smoothing algorithm of \cite{Kim1994}:\footnote{Notice that the Hamilton filter requires a forward pass through the observations, while the Kim smoother runs backward.}
$$\ddot{\bm{\xi}}_{gt}=\left[\bm{F}_g^\top\left({\ddot{\bm{\xi}}_{gt+1}}\oslash{\ddot{\bm{\xi}}_{gt+1|t}}\right)\right]\odot\ddot{\bm{\xi}}_{gt|t},$$ for $t=T-1,\dots,1$, starting from $\ddot{\bm{\xi}}_{gT}=\ddot{\bm{\xi}}_{gT|T}$.\footnote{The operator $\oslash$ denotes the element-by-element division.}\\
\noindent {\bf CM-Step 1}:
In the first CM-step, we partition the parameter vector as
$\bm{\Theta^{B}}=\left\lbrace\bm{\Theta}_1^B,\bm{\Theta}_2^B,\bm{\Theta}_3^B\right\rbrace$, where $\bm{\Theta}_1^B=\left\lbrace\rho_j^{(g)},\bm{\Pi}^{(g)},\bm{\phi}_{j}^{(g)};  j =1,\dots,J;g=1,\dots, G\right\rbrace$, $\bm{\Theta}_2^B=\left\lbrace\bm{\mu}^{(g)}; g=1,\dots,G\right\rbrace$, $\bm{\mu}^{(g)}=\left(\bm{\mu}^{(g)\top}_{(1)},\dots,\bm{\mu}^{(g)\top}_{(K_g)}\right)^\top$, with $\bm{\mu}^{(g)}_{(k)}=\left(\mu^{(g)}_{k1},\dots,\mu^{(g)}_{kJ}\right)^\top$ for $k=1,\dots,K_g$. Finally, $\bm{\Theta}_3^B=\left\lbrace\bm{\Sigma}^{(g)}_j;j=1,\dots,J;g=1,\dots,G\right\rbrace$. 

We maximize the conditional expectation of the CDLL in
\eqref{eq:CDLL_block} with respect to $\bm{\Theta}_1^B$, holding
$\bm{\Theta}_2^B$ and $\bm{\Theta}_3^B$ fixed at their current values,
$\dot{\bm{\Theta}}_2^B$ and $\dot{\bm{\Theta}}_3^B$, respectively.
The resulting updates are
\begin{align}
\ddot{\rho}^{(g)}_j&= \ddot{\xi}^{(1)}_{g0j} ,  \ \quad \ddot{p}^{(g)}_{ij}= \dfrac{\sum_{t=1}^T\ddot{\xi}_{gt(ij)}}{\sum_{t=1}^T\sum_{j=1}^{J}\ddot{\xi}_{gt(ij)}}, \label{eq:trans_prob_ms_block_ar}\\
\ddot{\bm{\phi}}_j^{(g)}&=\left[{\sum_{m(j)}}\dot{\bm X}_{m}^{*(g)}{^\top}\left(\dot{\bm{\Sigma}}_j^{(g)}{^{-1}}\otimes\ddot{\bm{\Xi}}_{gm}\right)\dot{\bm X}_{m}^{*(g)}\right]^{-1}\left[ \sum_{m(j)}\dot{\bm X}_{m}^{*(g)}{^\top}\left(\dot{\bm{\Sigma}}_j^{(g)}{^{-1}}\otimes\ddot{\bm{\Xi}}_{gm}\right)\dot{\bm{y}}_m^{*(g)}\right],
\end{align}
for $i,j=1,\dots,J$, $g=1,\dots,G$, where $\bm{\Xi}_{gm}=\mathrm{diag}(\bm{\xi}_{g(m)})$, $\bm{\xi}_{g(m)}=\left(\xi_{g1m},\dots,\xi_{gTm}\right)^\top$,  $\bm{y}_{m}^{*(g)}=\left(\bm{y}_{(1)m}^{*(g)\top},\dots,\bm{y}_{(K_g)m}^{*(g)\top}\right)^\top$,  $\bm{y}^{*(g)}_{(k)m}=\bm{y}^{(g)}_{(k)}-\bm{1}_T\left(\bm{\iota^\top}_m\bm{L}_0^\top{\bm{\mu}^{(g)}_{(k)}}\right)$, $\bm{y}^{(g)}_{(k)}=\left(y_{gk1},\dots,y_{gkT}\right)^\top$ for $k=1,\dots,K_g$.
$$\bm{X}^{*(g)}_{m}=\begin{bmatrix}
\bm{x}_{(1)m}^{*(g)} & \ldots & \bm 0 & \ldots & \bm 0\\
\vdots & & \vdots & & \vdots  \\
\bm 0 & \ldots & \bm{x}_{(k)m}^{*(g)} & \ldots & \bm 0 \\
\vdots & & \vdots & & \vdots  \\
\bm 0 & \ldots &\bm 0 & \ldots & \bm{x}_{(K_g)m}^* \\
\end{bmatrix},$$\\
where $\bm{x}^{*(g)}_{(k)m}=\bm{x}^{(g)}_{(k)}-\bm{1}_T\left(\bm{\iota^\top}_m\bm{L}_1^\top\bm{\mu}_{(k)}^{(g)}\right)$, $\bm{x}^{(g)}_{(k)}=\left(y_{gk0},\dots,y_{gkT-1}\right)^\top$  for $k=1,\dots,K_g$.\footnote{$\bm{L}_0=\bm{I}_J\otimes\bm{1}^\top_J$, $\bm{L}_{1}=\bm{1}_{J}^\top\otimes\bm{I}_J$, $\bm{\iota}_m$ is the $m$th column of the $ M\times M$ identity matrix, and $\sum_{m(j)}$ is the sum over all values of the index $m$ associated with regime $j$.}  
\\{\bf CM-Step 2}:
In the second CM-step, we maximize the conditional expectation of the CDLL with respect to $\bm{\Theta}_2^B$, holding $\bm{\Theta}_1^B$ and $\bm{\Theta}_3^B$ fixed at $\ddot{\bm{\Theta}}_1^B$ and $\dot{\bm{\Theta}}_3^B$, respectively. This yields the following update for $\bm{\mu}^{(g)}$:
\begin{align}
\ddot{\bm\mu}^{(g)}=&\left(\sum_{j=1}^{J}\sum_{m(j)} \ddot T_{gm}\ddot{\bm{X}}^{\mu(g)}_m{^\top}\dot{\bm{\Sigma}}_j^{(g)}{^{-1}}\ddot{\bm{ X}}^{\mu(g)}_m\right)^{-1} \nonumber\\
&\left\lbrace\sum_{j=1}^{J}\left[\left(\sum_{m(j)}\left(\ddot{\bm{X}}_m^{\mu(g)}{^\top}\dot{\bm{\Sigma}}_j^{(g)-1}\right)\otimes\ddot{\bm{\xi}}_{g(m)}^\top\right)\left(\bm{y}^{(g)}-\bm{X}^{(g)}\ddot{\bm{\phi}}^{(g)}_j\right) \right]\right\rbrace, 
\end{align}
 for $g=1,\dots,G$, with $\ddot T_{gm}=\sum_{t=1}^T\ddot{\xi}_{gtm}$, $\bm{X}^{\mu(g)}_m=\left(\bm{I}_{K_g}\otimes\bm{\iota}^\top_m\right)\bm{X}^{\mu(g)} $, $\bm{X}^{\mu(g)}=\left(\bm{I}_{K_g}\otimes\bm{L}^\top_0\right)-\sum_{j=1}^{J}\left(\bm{\Phi}^{(g)}_j\otimes\bm{L}^\top_{1j}\right)$,  $\bm{y}^{(g)}=\left(\bm{y}_{(1)}^{(g)}{^\top},\dots,\bm{y}_{(K_g)}^{(g)\top}\right)^\top$, while 
 $$\bm{X}^{(g)}=\begin{bmatrix}
\bm{x}^{(g)}_{(1)} & \ldots & \bm 0 & \ldots & \bm 0\\
\vdots & & \vdots & & \vdots  \\
\bm 0 & \ldots & \bm{x}^{(g)}_{(k)} & \ldots & \bm 0 \\
\vdots & & \vdots & & \vdots  \\
\bm 0 & \ldots &\bm 0 & \ldots & \bm{x}^{(g)}_{(K_g)} \\
\end{bmatrix},$$ 
for $g=1,\dots,G$.\footnote{$\bm{L}_{1j}=\bm{\iota}^\top_j\otimes\bm{I}_J$, for $j=1,\dots,J$.}\\
{\bf CM-Step 3:}
In the third CM-step, we maximize the conditional expectation of the CDLL with respect to $\bm{\Theta}_3^B$, holding $\bm{\Theta}_1^B$ and $\bm{\Theta}_2^B$ fixed at $\ddot{\bm{\Theta}}_1^B$ and $\ddot{\bm{\Theta}}_2^B$, respectively. The update for $\bm{\Sigma}^{(g)}_j$, for $j=1,\dots,J$ and $g=1,\dots,G$, is given by
\begin{equation}
\ddot{\bm{\Sigma}}_j^{(g)}=\ddot T_{gj}^{(1)}{^{-1}}\left[\sum_{m(j)}\ddot{\bm{U}}_m^{(g)\top}\ddot{\bm{\Xi}}_{gm}\ddot{\bm{U}}_m^{(g)}\right], 
\end{equation}

where $\ddot T^{(1)}_{gj}=\sum_{m(j)}\sum_{t=1}^T\ddot{\xi}_{gtm}$, while $$\bm{U}^{(g)}_m=\left[\bm{y}_{(1)m}^{*(g)}-\phi^{(g)}_{1j}\bm{x}_{(1)m}^{*(g)},\dots,\bm{y}_{(K_g)m}^{*(g)}-\phi^{(g)}_{K_gj}\bm{x}_{(K_g)m}^{*(g)}\right].$$

For the HB($G$)-MS($J$)-DVAR($1$) the same TPM and the same initial state distribution are assumed for all $G$ blocks. Then, the updating equations for $p_{ij}$ and $\rho_j$ differ from those in \eqref{eq:trans_prob_ms_block_ar} and are given by
$$\ddot{\rho}_{j}= G^{-1}\sum_{g=1}^G\ddot{\xi}^{(1)}_{g0j} ,  \ \quad \ddot{p}_{ij}= \dfrac{\sum_{g=1}^G\sum_{t=1}^T\ddot{\xi}_{gt(ij)}}{\sum_{g=1}^G\sum_{t=1}^T\sum_{j=1}^{J}\ddot{\xi}_{gt(ij)}},
$$
for $i,j=1,\dots,J$, whereas all remaining CM-steps are unchanged.
The E-step and the three CM-steps are iterated  until the increase in the observed log-likelihood between two consecutive iterations becomes smaller than a prescribed tolerance, set here to $10^{-8}$.

\section{MLE Covariance matrix}\label{covest}
The asymptotic covariance matrix of the MLE for MS models can be estimated using the so-called Outer Product of the Gradient (OPG) estimator \citep{Hamilton:1996:score}, which is based on the first-order derivatives of the log-likelihood function. In this section, we describe how the analytical first-order derivatives can be computed.\footnote{Since generally $\bm{\rho}^{(g)}$ cannot be consistently estimated \citep[see][]{Cappe:2005}, it is treated as fixed for covariance estimation. Furthermore, only the $J(J-1)$ free transition probabilities enter the first-derivative vector.}

Let $\bm{h}_{t}(\bm{\Theta}^B)$, for $t=1,\dots,T$, denote the contribution of the $t$th observation to the score, that is, the gradient of the conditional log-likelihood contribution in \eqref{eq:log_likelihood_block}. It is defined as
$\bm{{h}}_{t}\left(\bm{\Theta}^B\right)=\left(\bm{h}_{1t}(\bm{\Theta}^{(1)})^\top,\dots,\bm{h}_{Gt}(\bm{\Theta}^{(G)})^\top\right)^\top$
where $\bm{h}_{gt}(\bm{\Theta}^{(g)})=\dfrac{\partial\mathrm{log} f(\bm{y}_{gt}|\mathcal{I}_{gt-1};\bm{\Theta}^{(g)})}{\partial\bm{\Theta}^{(g)}} $ for $g=1,\dots,G$.
For B($G$)-MS($J$)-DVAR($1$), the score with respect to $\bm{\alpha}^{(g)}$ is given by
\begin{equation*}
\dfrac{\partial\mathrm{log} f(\bm{y}_{gt}|\mathcal{I}_{gt-1};\bm{\Theta}^{(g)})}{\partial\bm{\alpha}^{(g)}}=\sum_{i=1}^{J}\sum_{j=1}^{J}\bm{\psi}_{gt(ij)}{\xi}_{gt(ij)|t}+ \sum_{\tau=1}^{t-1}\sum_{i=1}^{J}\sum_{j=1}^{J}\bm{\psi}_{g\tau(ij)}\left(\xi_{g\tau(ij)|t}-\xi_{g\tau(ij)|t-1}\right),  
\end{equation*}
where $\bm{\psi}_{gt(ij)}=\dfrac{\partial\mathrm{log} f(\bm{y}_{gt}|\mathcal{I}_{gt-1},s_{gt}=j,s_{gt-1}=i;\bm{\alpha}^{(g)})}{\partial\bm{\alpha}^{(g)}}$ is the gradient of the conditional log-density given the current and previous states. Its elements can be computed as follows:\footnote{The smoothed probabilities ${\xi}_{g\tau(ij)|t}$ can be derived by slightly modifying Kim's algorithm \citep[see][]{Krolzig:1997}.}
\begin{equation*}
\begin{split}
\dfrac{\partial\mathrm{log} f(\bm{y}_{gt}|\mathcal{I}_{gt-1},s_{gt}=j,s_{gt-1}=i;\bm{\alpha}^{(g)})}{\partial{\bm{\phi}}^{(g)}_j}&= \bm{X}^{*\top}_{gmt}\bm{\Sigma}_j^{(g)-1}\left(\bm{y}^{*}_{gmt}-\bm{X}^{*}_{gmt}\bm{\phi}^{(g)}_j\right), \\
\dfrac{\partial\mathrm{log} f(\bm{y}_{gt}|\mathcal{I}_{gt-1},s_{gt}=j,s_{gt-1}=i;\bm{\alpha}^{(g)})}{\partial{\bm{\mu}^{(g)}}}&={\bm{X}}^{\mu(g)\top}_m{\bm{\Sigma}}_j^{(g)-1}\left(\bm{y}_{gt}-\bm{X}_{gt}\bm{\phi}^{(g)}_j-{\bm{X}}^{\mu(g)}_m\bm{\mu}^{(g)}\right), \\
\dfrac{\partial\mathrm{log} f(\bm{y}_{gt}|\mathcal{I}_{gt-1},s_{gt}=j,s_{gt-1}=i;\bm{\alpha}^{(g)})}{\partial{\bm{\sigma^{(g)}_j}}}&=-\dfrac{1}{2}\bm{D}_{K_g}^\top\mathrm{vec}\left[\bm{\Sigma}_j^{(g)-1}-\bm{\Sigma}_j^{(g)-1}\left(\bm{y}^{*}_{gmt}-\bm{X}^{*}_{gmt}\bm{\phi}^{(g)}_j\right) \right. \\
&\left.\left(\bm{y}^{*}_{gmt}-\bm{X}^{*}_{gmt}\bm{\phi}^{(g)}_j\right)^\top\bm{\Sigma}_j^{(g)-1}\right] , 
\end{split}
\end{equation*}
These expressions hold for $i,j=1,\dots,J$, $t=1,\dots,T$ and $g=1,\dots,G$, where $\bm{X}^{*}_{gmt}=\mathrm{diag}(\bm{x}^{*}_{gmt})$, $\bm{x}^{*}_{gmt}=\left({x}^*_{g1mt},\dots,{x}^*_{gK_gmt}\right)^\top$, $\bm{y}^{*}_{gmt}=\left({y}^*_{g1mt},\dots,{y}^*_{gK_gmt}\right)^\top$,
$\bm{X}_{gt}=\mathrm{diag}(\bm{x}_{gt})$ and $\bm{x}_{gt}=\left(y_{g1t-1},\dots,y_{gK_gt-1}\right)^\top$.
Moreover $\bm{\sigma_j}^{(g)}=\mathrm{vech}(\bm{\Sigma}^{(g)}_j)$ and  $\bm{D}_{K_g}$ denotes the
$K_g^2\times K_g(K_g+1)/2$ duplication matrix.\\
The score with respect to the transition probability $p_{ij}^{(g)}$ is given by
\begin{equation*}
\begin{split}
 \dfrac{\partial\mathrm{log} f(\bm{y}_{gt}|\mathcal{I}_{gt-1};\bm{\Theta}^{(g)})}{\partial p^{(g)}_{ij}}&=p^{(g)}_{ij}{^{-1}}{\xi}_{gt(ij)|t} - p_{iJ}^{(g)}{^{-1}}{\xi}_{gt(iJ)|t}       \\
&+ p_{ij}^{(g)}{^{-1}}\sum_{\tau=1}^{t-1}\left(\xi_{g\tau(ij)|t}-\xi_{g\tau(ij)|t-1}\right) - p_{iJ}^{(g)}{^{-1}}\sum_{\tau=1}^{t-1}\left(\xi_{g\tau(iJ)|t}-\xi_{g\tau(iJ)|t-1}\right),   
\end{split}
\end{equation*}
for $i=1,\dots,J$, $j=1,\dots,J-1$, $t=1,\dots,T$ and $g=1,\dots,G$.\\
The OPG estimator of the covariance matrix of the MLE is then given by
 $$\widehat{\text{Var}}(\bm{\hat{\Theta}}^B)=\begin{bmatrix}
\left(\sum_{t=1}^T\bm{h}_{1t}(\bm{\hat{\Theta}}^{(1)})\bm{h}_{1t}(\bm{\hat{\Theta}}^{(1)})^\top\right)^{-1} & \ldots & \bm 0 \\
\vdots & \ddots & \vdots \\
\bm 0 & \ldots & \left(\sum_{t=1}^T\bm{h}_{Gt}(\bm{\hat{\Theta}}^{(G)})\bm{h}_{Gt}(\bm{\hat{\Theta}}^{(G)})^\top\right)^{-1}  \\
\end{bmatrix}$$ 
where  $\bm{h}_{gt}(\bm{\hat{\Theta}}^{(g)})$ denotes the score contribution of the $t$th observation, evaluated at the MLE, $\bm{\Theta}^{(g)}=\bm{\hat{\Theta}}^{(g)}$ for $g=1,\dots,G$.\\
For HB($G$)-MS($J$)-DVAR(1), the score with respect to the transition probability $p_{ij}$ is given by
\begin{equation*}
\begin{split}
 \dfrac{\partial\mathrm{log} f(\bm{y}_{t}|\mathcal{I}_{t-1};\bm{\Theta}^B)}{\partial p_{ij}}&=p_{ij}{^{-1}}\sum_{g=1}^G{\xi}_{gt(ij)|t} - p_{iJ}{^{-1}}\sum_{g=1}^G{\xi}_{gt(iJ)|t}       \\
&+ p_{ij}{^{-1}}\sum_{\tau=1}^{t-1}\sum_{g=1}^G\left(\xi_{g\tau(ij)|t}-\xi_{g\tau(ij)|t-1}\right) - p_{iJ}{^{-1}}\sum_{\tau=1}^{t-1}\sum_{g=1}^G\left(\xi_{g\tau(iJ)|t}-\xi_{g\tau(iJ)|t-1}\right),   
\end{split}
\end{equation*}
for $i=1,\dots,J$, $j=1,\dots,J-1$, $t=1,\dots,T$.
Under the homogeneity restriction, the transition probabilities are common to the $G$ blocks,
so the OPG estimator is obtained via the full inverse
\[
\widehat{\text{Var}}(\hat{\bm{\Theta}}^{B}) =
\left(\sum_{t=1}^{T} \bm{h}_{t}(\hat{\bm{\Theta}}^{B}) \bm{h}_{t}(\hat{\bm{\Theta}}^{B})^{\top}\right)^{-1},
\]
where $\bm{h}_{t}(\hat{\bm{\Theta}}^{B})$ stacks the $G$ block-specific score vectors with respect to
$\bm{\alpha}^{(g)}$, for $g=1,\dots,G$, together with the single $J(J-1)\times 1$ score vector for
the common transition probabilities $p_{ij}$, evaluated at the MLE $\hat{\bm{\Theta}}^{B}$.
\clearpage

\bibliography{biblio.bib}

\end{document}